\documentclass[
  aps,
  prc,
  reprint,
  superscriptaddress,
  longbibliography,
  nofootinbib
]{revtex4-2}
\usepackage[compatibility=false]{caption}
\usepackage{amsmath}
\usepackage{amsfonts}
\usepackage{graphicx}
\usepackage{units}
\usepackage{url}
\usepackage[normalem]{ulem}
\usepackage{float}
\usepackage{subfig}
\usepackage[dvipsnames]{xcolor}
\usepackage{color}
\usepackage{tabularray}
\usepackage[export]{adjustbox}
\usepackage{placeins}

\usepackage[hidelinks]{hyperref}

\newcommand{\E}{\mathcal{E}}
\newcommand{\B}{\mathcal{B}}

\begin{document}

%\title{Exact Solutions for Electromagnetic Fields in Relativistic Viscous Hydrodynamics}
%\title{Electromagnetic Field Solutions for Relativistic Hydrodynamics}
%\title{Relativistic Hydrodynamic Solutions for Electromagnetic Fields: }
\title{Relativistic Viscous Hydrodynamics coupled to Electromagnetic Fields:\\ Analytical Solutions and Numerical Benchmarks}

\author{Vin\'icius S. Fran\c{c}\~ao}
\email[]{silva.vinisp@gmail.com}
\affiliation{Instituto de F\'{i}sica, Universidade de S\~ao Paulo, Rua do Mat\~ao  1371, 05508-090 S\~ao Paulo-SP, Brazil}

\author{Jonatan de O. Sola}
\email[]{jsola013@gmail.com}
\affiliation{Instituto de F\'{i}sica, Universidade de S\~ao Paulo, Rua do Mat\~ao 1371,  05508-090 S\~ao Paulo-SP, Brazil}

\author{Kevin P. Pala} 
\affiliation{Instituto de F\'{i}sica, Universidade de S\~ao Paulo, Rua do Mat\~ao 1371,  05508-090 S\~ao Paulo-SP, Brazil}
%\affiliation{Illinois Center for Advanced Studies of the Universe \& Department of Physics,
%University of Illinois Urbana-Champaign, Urbana, Illinois 61801, USA}

\author{Fr\'ed\'erique Grassi}
\affiliation{Instituto de F\'{i}sica, Universidade de S\~ao Paulo, Rua do Mat\~ao 1371,  05508-090 S\~ao Paulo-SP, Brazil}

\author{André V. Giannini}
\affiliation{Faculdade de Ci\^encias Exatas e Tecnologia,
Universidade Federal da Grande Dourados, CEP 79804-970, Dourados, MS, Brazil}
\affiliation{Departamento de F\'isica, Universidade do Estado de Santa Catarina,
CEP 89219-710 Joinville, SC, Brazil}

\author{Gabriel S. Denicol}
\affiliation{Instituto de F\'isica, Universidade Federal Fluminense, Niter\'oi, Rio de Janeiro, 24210-346, Brazil}

\date{\today}

\begin{abstract}
We derive new exact solutions of Maxwell's equations for electromagnetic fields generated by finite electric charge densities transported by Bjorken and Gubser flows, neglecting charge diffusion and electromagnetic backreaction on the fluid. These solutions provide complementary benchmarks for the evolution of electromagnetic fields in relativistic fluids undergoing longitudinal and transverse expansion. We developed a $(3+1)$-dimensional numerical framework that simultaneously solves Maxwell's equations and the equations of motion of relativistic viscous hydrodynamics using the Smoothed Particle Hydrodynamics (SPH) method. Our numerical results show good agreement with the analytical electromagnetic solutions and the corresponding hydrodynamic profiles. We subsequently employ the Gubser configuration as an initial condition to investigate electromagnetic backreaction on the fluid. We find that electromagnetic fields generated by charges carried by the fluid can appreciably modify the energy density, transverse flow, and shear-stress profiles, even in the absence of charge diffusion. The numerical framework developed in this work provides a basis for more comprehensive investigations of the coupled evolution of electromagnetic fields and dissipative relativistic fluids, ultimately aiming at assessing the impact of electromagnetic fields on the phenomenology of heavy-ion collisions.
\end{abstract}


\maketitle

\section{Introduction}

The quark-gluon plasma (QGP), a deconfined state of strongly interacting matter produced in ultrarelativistic heavy-ion collisions in accelerators, such as the Relativistic Heavy-Ion Collider (RHIC) and the Large Hadron Collider (LHC), exhibits remarkable collective behavior and is well described by relativistic hydrodynamics with small dissipative corrections~\cite{ARSENE20051,ADCOX2005184,BACK200528,ADAMS2005102,
heinz2013collective,doi:10.1142/S0217751X13400113}. In addition to the high temperatures and energy densities reached in these collisions, intense electromagnetic fields are generated by the ultrarelativistic motion of the electric charges carried by the incoming nuclei. During the earliest stages of the collision, magnetic field strengths are estimated to reach $10^{18}$--$10^{19}$ Gauss, exceeding by several orders of magnitude those observed in astrophysical
systems such as magnetars~\cite{Kharzeev2008,doi:10.1142/S0217751X09047570}. Although these fields decay rapidly in vacuum, their evolution can be substantially modified by the electromagnetic response of the conducting medium produced in the collision~\cite{Gursoy:2014aka,Huang:2022qdn,Huang:2024aob,Tuchin:2013apa}.

The presence of such intense electromagnetic fields opens the possibility of investigating a variety of phenomena in strongly interacting matter, including those associated with the chiral structure of quantum chromodynamics~\cite{PhysRevD.78.074033}. More generally, electromagnetic fields can influence the transport properties and collective dynamics of the QGP, leaving signatures in the final-state observables measured in heavy-ion collisions~\cite{Gursoy:2014aka,Gursoy:2018yai,Inghirami:2019mkc, Nakamura:2022idq}. Quantitative investigations of these phenomena require a consistent description of the interplay between the expanding fluid and the electromagnetic fields.

Considerable progress has been made in the development of theoretical and numerical frameworks for relativistic magnetohydrodynamics (RMHD). In particular, formulations of second-order dissipative RMHD have been derived from kinetic theory for both nonresistive~\cite{Denicol:2018rbw,Panda:2020zhr,Kushwah:2024zgd} and resistive fluids~\cite{Denicol:2019iyh,Panda:2021pvq,Kushwah:2025jsb}. Numerical implementations of ideal RMHD have been developed and applied to the description of relativistic heavy-ion collisions~\cite{Inghirami:2016iru,Inghirami:2019mkc}, with subsequent developments extending these investigations
to media with finite electrical conductivity~\cite{Nakamura:2022wqr,Nakamura:2022idq,Sengupta:2026atc}. The role of transient charge-diffusion dynamics has also been investigated numerically within a second-order dissipative RMHD framework for transversely homogeneous systems~\cite{Dash:2022xkz}.

Despite these developments, simultaneously accounting for viscous effects, the dynamical evolution of electromagnetic fields, and their backreaction on the fluid remains a challenging problem. In particular, recent investigations have employed relativistic viscous hydrodynamics to describe the expanding medium while neglecting the influence of the electromagnetic fields on its evolution~\cite{Huang:2022qdn,Huang:2024aob}. Understanding under which conditions this approximation is justified is important for assessing the role of electromagnetic fields in the collective dynamics of strongly interacting matter.

Another important aspect of this problem concerns the origin of the electromagnetic fields. In heavy-ion collisions, these fields receive contributions not only from spectator charges but also from electric charges carried by the expanding medium. While the former can be treated as external sources, the latter are transported by the fluid and thus depend on its hydrodynamic evolution. The relative importance of these contributions is expected to depend on the collision geometry, beam energy, and transport properties of the medium. In particular, the fraction of nucleons participating in the collision increases significantly toward central collisions, motivating a closer investigation of the electromagnetic fields generated by charges associated with the participant
sector. The relevance of such fields has been demonstrated in phenomenological studies of charge-dependent collective flow~\cite{Gursoy:2018yai} and in analytical investigations of electromagnetic fields generated by charges transported by a longitudinally expanding fluid \cite{Dash:2023kvr}. A consistent description of these fields ultimately requires the simultaneous evolution of the electric charge distribution, the electric current, and the electromagnetic fields.

In this work, we develop a numerical framework, based on the smoothed particle hydrodynamics (SPH) method, that simultaneously solves Maxwell's equations and the equations of motion of relativistic viscous hydrodynamics. As a first step, we neglect charge diffusion, so that the electric current is determined entirely by the local electric charge density and fluid four-velocity. Unlike in ideal magnetohydrodynamics, however, the electric field in the local rest frame of the fluid is allowed to be nonvanishing and can exert a force on the charged fluid.

To validate our numerical implementation, we construct exact electromagnetic field configurations generated by finite electric charge densities transported by Bjorken and Gubser flows. Electromagnetic extensions of these flows have previously been investigated in several settings, including ideal magnetohydrodynamics~\cite{shokri2018evolution,Shokri2018,ROY201545}, resistive magnetohydrodynamics with departures from Bjorken flow \cite{Kord:2019nko}, and electromagnetic fields generated by participant charges on a prescribed Bjorken background~\cite{Dash:2023kvr}. Here, we construct explicit solutions of Maxwell's equations on prescribed hydrodynamic backgrounds, neglecting electromagnetic backreaction in the analytical construction. These solutions provide benchmarks for the numerical evolution of electromagnetic fields generated by electric charges in viscous relativistic fluids undergoing longitudinal and transverse expansion.

We subsequently employ our numerical framework to investigate electromagnetic backreaction, taking the charged Gubser configuration as the initial condition for the fully coupled evolution. We find that the electromagnetic fields can appreciably modify the energy density, transverse flow, and shear-stress profiles, even in the absence of charge diffusion. Interestingly, these modifications of the hydrodynamic evolution are accompanied by comparatively small changes in the electromagnetic field profiles. Our results thus illustrate that the ability to accurately describe the evolution of electromagnetic fields on a
prescribed hydrodynamic background does not necessarily justify neglecting their influence on the fluid.

This paper is organized as follows. In Sec.~\ref{sec:hydrodynamics}, we introduce the equations of motion of relativistic viscous hydrodynamics coupled
to Maxwell's equations. In Sec.~\ref{sec:exactsolutions}, we derive exact solutions of Maxwell's equations on prescribed Bjorken and Gubser flow backgrounds in the presence of finite electric charge densities. In Sec.~\ref{sec:numericalimplementation}, we describe the numerical implementation of the coupled equations using the smoothed particle hydrodynamics method. In Sec.~\ref{sec:benchmarks}, we employ the solutions previously derived to validate our numerical framework. In Sec.~\ref{sec:backreaction}, we investigate the effects of electromagnetic backreaction on the evolution of a viscous fluid undergoing longitudinal and transverse expansion. Finally, in Sec.~\ref{sec:conclusions}, we summarize our main results and discuss perspectives for future investigations.

We adopt natural units $c=\hbar=k_B=e=1$ and the mostly-minus metric signature. The covariant derivative associated with $g_{\mu\nu}$ is denoted by $d_\mu$.  The {covariant Levi-Civita tensor} is denoted as $\varepsilon_{\mu \nu \alpha \beta}$ and we choose the orientation $\varepsilon_{0123}=\sqrt{-g}$, where $g=\det(g_{\mu\nu})$, so that $\varepsilon^{0123}=-1/\sqrt{-g}$.

\section{Relativistic Viscous Hydrodynamics Coupled to Maxwell's Equations}
\label{sec:hydrodynamics}

We begin by establishing the equations of motion for a relativistic 
dissipative fluid interacting with dynamical electromagnetic fields. The hydrodynamic degrees of freedom are the local energy density 
$\epsilon$, electric charge density $n_Q$, four-velocity $u^\mu$, 
bulk viscous pressure $\Pi$, shear-stress tensor $\pi^{\mu\nu}$, 
and charge-diffusion current $V_Q^\mu$. We work in the Landau frame \cite{Landau}, 
defined by, 
\begin{equation}
    T_H^{\mu\nu}u_\nu=\epsilon u^\mu
\end{equation}
where $T_H^{\mu\nu}$ is the fluid contribution to the energy-momentum tensor. In this frame,
\begin{equation}
    T_H^{\mu\nu}=\epsilon u^\mu u^\nu
    -(P+\Pi)\Delta^{\mu\nu}+\pi^{\mu\nu},
\end{equation}
where $P$ is the equilibrium pressure and 
$\Delta^{\mu\nu}=g^{\mu\nu}-u^\mu u^\nu$ projects orthogonally 
to the normalized four-velocity, $u_\mu u^\mu=1$. The shear-stress 
tensor is symmetric, traceless, and orthogonal to the four-velocity: 
$\pi^{\mu\nu}=\pi^{\nu\mu}$, $\pi^\mu{}_\mu=0$, and 
$u_\mu\pi^{\mu\nu}=0$. The electric current is decomposed as
\begin{equation}
    J_Q^\mu=n_Q u^\mu+V_Q^\mu,\qquad u_\mu V_Q^\mu=0,
\end{equation}
where $V_Q^\mu$ describes the transport of electric charge relative 
to the local rest frame of the fluid.

The electromagnetic field is represented by the antisymmetric 
field-strength tensor $F^{\mu\nu}$ and its Hodge dual,
\begin{equation}
    G^{\mu\nu}=\frac{1}{2}
    \varepsilon^{\mu\nu\alpha\beta}F_{\alpha\beta}.
    \label{eq:dualhodge}
\end{equation}
It is convenient to express these tensors in terms of the electric 
and magnetic fields measured in the local rest frame of the fluid,
\begin{align}
    \E^\mu&=F^{\mu\nu}u_\nu,\\
    \B^\mu&=G^{\mu\nu}u_\nu.
\end{align}
Both four-vectors are orthogonal to $u^\mu$ and therefore contain 
three independent components each. Conversely, the field tensors 
can be expressed as
\begin{align}
    F^{\mu\nu}&=\E^\mu u^\nu-\E^\nu u^\mu
    +\varepsilon^{\mu\nu\alpha\beta}u_\alpha\B_\beta,
    \label{eq:fmunu}\\
    G^{\mu\nu}&=\B^\mu u^\nu-\B^\nu u^\mu
    -\varepsilon^{\mu\nu\alpha\beta}u_\alpha\E_\beta.
    \label{eq:gmunu}
\end{align}

The dynamics of the electromagnetic fields is governed by 
Maxwell's equations,
\begin{align}
    d_\mu F^{\mu\nu}&=\mu_0 J_Q^\nu,\label{eq:inhomomax}\\
    d_\mu G^{\mu\nu}&=0.\label{eq:homomax}
\end{align}
Here, $d_\mu$ denotes the covariant derivative and $\mu_0$ 
is the vacuum permeability. Taking the covariant divergence 
of Eq.~\eqref{eq:inhomomax} and exploiting the antisymmetry 
of $F^{\mu\nu}$, one obtains the electric charge conservation law,
\begin{equation}
    d_\mu J_Q^\mu=0.
    \label{eq:electricconservation}
\end{equation}
Using the identity
$d_\mu X^{\mu\nu}=\partial_\mu(\sqrt{-g}X^{\mu\nu})/\sqrt{-g}$,
valid for antisymmetric rank-two tensors, Maxwell's equations 
can be expressed in general coordinates as
\begin{align}
    \partial_\mu(\sqrt{-g}F^{\mu\nu})
    &=\mu_0\sqrt{-g}J_Q^\nu,\label{eq:inhomomax2}\\
    \partial_\mu(\sqrt{-g}G^{\mu\nu})&=0.
\end{align}
The spatial components ($\nu=i$) of these equations govern 
the evolution of the six independent electromagnetic field 
components, which can be parametrized by $F^{0i}$ and $G^{0i}$. 
The temporal components ($\nu=0$), on the other hand, do not 
contain time derivatives and constitute two constraint equations,
\begin{align}
    \partial_i(\sqrt{-g}F^{i0})
    &=\mu_0\sqrt{-g}J_Q^0,\\
    \partial_i(\sqrt{-g}G^{i0})&=0.
    \label{eq:gauss_constraints}
\end{align}
These correspond to Gauss's laws for the electric and magnetic 
fields, respectively, and must be satisfied by the initial 
conditions. If satisfied initially, they are preserved by 
Maxwell's evolution equations provided that electric charge 
is conserved.

Finally, contracting Eq.~\eqref{eq:inhomomax2} with the 
four-velocity, we obtain an expression relating the local 
electric charge density to the electromagnetic field,
\begin{equation}
    n_Q=\frac{u_\nu}{\mu_0\sqrt{-g}}
    \partial_\mu(\sqrt{-g}F^{\mu\nu}).
    \label{eq:electricchargefield}
\end{equation}
In the comoving coordinate systems employed in our analytical 
constructions, this expression reduces to Gauss's law for 
the electric field.

The coupling of the electromagnetic fields to the fluid is determined by conservation of the total energy-momentum tensor,
\begin{align}
    &d_\mu T^{\mu\nu}=0,\\
    &T^{\mu\nu}=T_H^{\mu\nu}+T_{EM}^{\mu\nu},
\end{align}
where the electromagnetic contribution is
\begin{equation}
    \mu_0 T_{EM}^{\mu\nu}=-F^{\mu\lambda}F^\nu{}_{\lambda}
    +\frac{1}{4}g^{\mu\nu}F^{\alpha\beta}F_{\alpha\beta}.
\end{equation}
Using the Maxwell equations, one obtains $d_\mu T_{EM}^{\mu\nu}=-F^{\nu\lambda}J_{Q\lambda}$ and, consequently, the fluid energy-momentum tensor obeys
\begin{equation}
    d_\mu T_H^{\mu\nu}=F^{\nu\lambda}J_{Q\lambda}.
    \label{eq:fluidelectricsource}
\end{equation}
The Lorentz force density on the right-hand side transfers energy and momentum from the electromagnetic field to the fluid.

To separate the energy and momentum equations, we introduce the comoving derivative $D=u^\mu d_\mu$, the spatial gradient $\nabla^\mu=\Delta^{\mu\nu}d_\nu$, the expansion rate $\theta=d_\mu u^\mu$, and the shear tensor $\sigma^{\mu\nu}=\Delta^{\mu\nu}_{\alpha\beta}d^\alpha u^\beta$, where we defined the double, symmetric and traceless projection operator
\begin{equation}    \Delta^{\mu\nu}_{\alpha\beta}=\frac{\Delta^\mu_\alpha\Delta^\nu_\beta+\Delta^\mu_\beta\Delta^\nu_\alpha}{2}-\frac{\Delta^{\mu\nu}\Delta_{\alpha\beta}}{3}.
\end{equation}
Contracting Eq.~\eqref{eq:fluidelectricsource} with $u_\nu$ yields
\begin{equation}
    D\epsilon+(\epsilon+P+\Pi)\theta-\pi^{\mu\nu}\sigma_{\mu\nu}
    =-\E^\nu V_{Q\nu},
    \label{eq:energydensity}
\end{equation}
where we used $u_\nu F^{\nu\lambda}=-\E^\lambda$. Similarly, projecting orthogonally to the four-velocity gives
\begin{align}
    \begin{split}
    &(\epsilon+P+\Pi)Du^\alpha-\nabla^\alpha(P+\Pi)
    +\Delta^\alpha{}_\nu d_\mu\pi^{\mu\nu}\\
    &\qquad=n_Q\E^\alpha+\varepsilon^{\alpha\beta\mu\nu}
      u_\beta\B_\mu V_{Q\nu}.
    \end{split}\label{eq:motion}
\end{align}
These equations distinguish two effects of the electric current. The diffusion current can exchange energy with the electromagnetic field even in the fluid rest frame, as expressed by the right-hand side of Eq.~\eqref{eq:energydensity}. The convective current, in contrast, does not contribute to this source term, but can accelerate the fluid through the electric force density $n_Q\E^\alpha$.

To close the fluid equations we need an equation of state and constitutive equations for the dissipative quantities. In the present work we neglect charge diffusion, setting $V_Q^\mu=0$, and employ the following Israel--Stewart-type relaxation equations~\cite{ISRAEL1979341} for bulk viscous pressure and shear stress:
\begin{align}
    &\tau_\Pi(D\Pi+\theta\Pi)+\Pi=-\zeta\theta,\label{bulk}\\
    &\tau_\pi\left(\Delta^{\mu\nu}_{\alpha\beta}D\pi^{\alpha\beta}
       +\frac{4}{3}\theta\pi^{\mu\nu}\right)+\pi^{\mu\nu}
       =2\eta\sigma^{\mu\nu}.\label{shear}
\end{align}
Here, $\zeta$ and $\eta$ are the bulk and shear viscosities, and $\tau_\Pi$ and $\tau_\pi$ are the corresponding relaxation times. In the limit of vanishing relaxation times, the equations reduce to the Navier--Stokes constitutive relations. The thermodynamic and transport input used in the numerical calculations is specified in Sec.~\ref{sec:benchmarks}. In particular, the equation of state employed below is independent of the electric charge density, so that charge does not affect the pressure directly.

We note that more general formulations of second-order dissipative relativistic magnetohydrodynamics have been derived from kinetic theory for both nonresistive \cite{Denicol:2018rbw,
Panda:2020zhr,Kushwah:2024zgd} and resistive
fluids~\cite{Denicol:2019iyh,Panda:2021pvq,Kushwah:2025jsb}. Such formulations contain additional couplings between the electromagnetic fields and the dissipative currents, which are not considered in the present work.

With $V_Q^\mu=0$, the electric current is purely convective and Eq.~\eqref{eq:electricconservation} reduces to
\begin{equation}
    Dn_Q+n_Q\theta=0.
    \label{eq:convective_charge}
\end{equation}
Together with Maxwell's equations, the fluid equations above define the coupled system studied in this work. %In the next section we first omit the Lorentz force from the fluid equations to construct exact Maxwell solutions on known hydrodynamic backgrounds; the force is restored when investigating electromagnetic backreaction.

\section{Exact Solutions for Electromagnetic Fields}

\label{sec:exactsolutions}

A standard test of a hydrodynamic code is its ability to reproduce known solutions of the equations of motion. Examples widely used for this purpose include the Landau--Khalatnikov solution \cite{PhysRevC.90.064907}, Bjorken flow \cite{bjorken1983highly}, Gubser flow \cite{gubser2010symmetry,PhysRevC.91.014903,v334-d32w}, and related solutions \cite{PhysRevC.105.L021902}. Electromagnetic extensions of Bjorken and Gubser flows have also been investigated in several settings, including
ideal magnetohydrodynamics~\cite{shokri2018evolution,
Shokri2018,ROY201545} and configurations in which
electromagnetic forces induce departures from Bjorken
flow~\cite{Kord:2019nko}. More recently, the electromagnetic fields generated by electric charges carried by a Bjorken-expanding fluid were investigated in Ref.~\cite{Dash:2023kvr}, where Maxwell's equations were solved on a prescribed hydrodynamic background using a Green's function approach.

Here, our objective is to construct analogous benchmarks for Maxwell's equations in the presence of a finite electric charge density. The difficulty is that the electromagnetic fields and their associated charge and current distributions may break the spacetime symmetries that determine the Bjorken and Gubser velocity profiles. In the presence of electromagnetic backreaction, these profiles may therefore cease to satisfy the fluid equations of motion. We circumvent this difficulty by prescribing the hydrodynamic background and neglecting the electromagnetic force in the fluid equations, while retaining the electromagnetic sources in Maxwell's equations. Then, the electromagnetic fields are allowed to break some of the symmetries of the prescribed hydrodynamic flow without spoiling the symmetries of the flow profile. We further neglect charge diffusion, so that $J_Q^\mu=n_Q u^\mu$. The solutions obtained in this manner are exact solutions of Maxwell's equations on the prescribed backgrounds, rather than of the fully coupled fluid-electromagnetic system. In particular, the sum of the fluid and electromagnetic energy-momentum tensors is not in general conserved under this one-way coupling. We first consider a purely longitudinal expansion using Bjorken flow, and then extend the construction to a flow that also expands in the transverse plane, by employing Gubser flow.

\subsection{Milne Coordinates}

We formulate the hydrodynamic evolution in Milne coordinates, $x^\mu = (\tau, x, y, \eta_S)$, with $t = \tau \cosh \eta_S$ and $z = \tau \sinh \eta_S$, so that
\begin{align}
    \tau = \sqrt{t^2 - z^2},  \quad \eta_S = \text{atanh}\left(\frac{z}{t}\right),
\label{eq:milnecoordinates}
\end{align}
    where $\tau$ is the longitudinal proper time and $\eta_S$ is the space rapidity. The metric in these coordinates is given by
\begin{align}
    &g_{\mu \nu} = \text{diag}(1, -1, -1, -\tau^2),
\end{align}
and, consequently, $\sqrt{-g} = \tau$. The only nonvanishing Christoffel symbols are
\begin{equation}
    \Gamma^0_{33} = \tau, \, \, \,
    \Gamma^{3}_{03} = \Gamma^{3}_{30} = \frac{1}{\tau} .
\end{equation}

\subsection{Solutions for Bjorken Flow}

Bjorken flow describes the early time longitudinal expansion of matter produced near midrapidity in relativistic heavy-ion collisions~\cite{bjorken1983highly}. The standard Bjorken solution assumes invariance under longitudinal boosts and longitudinal reflection, as well as translations and rotations in the transverse plane. These symmetries fix the four-velocity uniquely: in Milne coordinates, the fluid is at rest with respect to the coordinate grid,

\begin{align}
    u^\mu &= (1, 0, 0, 0), \label{eq:bjorken4velocity}
\end{align}
with vanishing four-acceleration,
\begin{equation}
    D u^\mu = 0.
\end{equation}
The same symmetries require that the scalar hydrodynamic fields depend solely on $\tau$, and that the coordinate components of the hydrodynamic tensors be independent of the spatial coordinates. Thus, when acting on these fields,
\begin{equation}
    \frac{\partial}{\partial x}
    = \frac{\partial}{\partial y}
    = \frac{\partial}{\partial \eta_S}
    = 0.
\label{eq:bjorkenderivatives}
\end{equation}

The vanishing acceleration illustrates the difficulty of including electromagnetic backreaction while retaining Bjorken symmetry. With $V_Q^\mu=0$, the electromagnetic force density in Eq.~\eqref{eq:motion} is $n_Q\E^\mu$. The hydrodynamic terms cannot balance a nonvanishing spatial force without departing from the assumed symmetry. As already mentioned, in the following we retain the Bjorken hydrodynamic solution but relax the symmetry constraints on the electromagnetic fields.

\subsubsection{Partial Differential Equations}
\label{sec:bjorkendiscuss}
Using the 4-velocity profile of the Bjorken model in Eq.~\eqref{eq:bjorken4velocity}, the charge conservation equation in Eq.~\eqref{eq:electricconservation} reduces to
\begin{equation}
    \partial_\tau(\tau n_Q)=0.\label{eq:continuitybjorken}
\end{equation}
We maintain translational invariance in the transverse plane but allow the electromagnetic fields to depend on space-rapidity.  In Milne coordinates Eq.~\eqref{eq:electricchargefield} becomes
\begin{equation}
    \mu_0 n_Q=\partial_{\eta_S} F^{30}.\label{eq:f031}
\end{equation}
Thus, if the electromagnetic fields were also boost invariant, the right-hand side would vanish, excluding a finite charge density. Allowing a rapidity-dependent longitudinal electric field therefore makes it possible to construct charged configurations without changing the prescribed velocity profile. Notice that the electric charge density itself need not break boost invariance.

To obtain the remaining Maxwell equations, it is convenient to use the temporal components $F^{0i}$ and $G^{0i}$ as the six independent field variables. From the duality relation in Eq.~\eqref{eq:dualhodge}, we have

\begin{align}
    &F^{31}=-\frac{G^{02}}{\tau},\\
    &F^{32}=\frac{G^{01}}{\tau},\\
    &G^{31}=\frac{F^{02}}{\tau},\\
    &G^{32}=-\frac{F^{01}}{\tau},
\end{align}
The remaining spatial components are $F^{12}=-\tau G^{03}$ and $G^{12}=\tau F^{03}$. Substituting into Eqs.~\eqref{eq:inhomomax} and \eqref{eq:homomax}, the Maxwell system separates into four independent sectors. In addition to Gauss's law, Eq.~\eqref{eq:f031}, the longitudinal electric sector satisfies
\begin{equation}
    \partial_\tau(\tau F^{30})=0.\label{eq:f032}
\end{equation}
The longitudinal magnetic sector satisfies
\begin{align}
    &\partial_{\eta_S}\!\left(G^{30}\right)=0,\\
    &\partial_\tau(\tau G^{30})=0,
\end{align}
and the two transverse sectors satisfy, respectively,
\begin{align}
    &\partial_\tau(\tau F^{01})-\partial_{\eta_S}G^{02}=0,\\
    &\partial_\tau(\tau G^{02})-\partial_{\eta_S}F^{01}=0,
\end{align}
and
\begin{align}
    &\partial_\tau(\tau F^{02})+\partial_{\eta_S}G^{01}=0,\\
    &\partial_\tau(\tau G^{01})+\partial_{\eta_S}F^{02}=0.
\end{align}
Since the fluid is comoving in Milne coordinates, the electric and magnetic four-vectors are obtained directly from these components,
\begin{align}
    &\E^\mu = F^{\mu\nu}u_\nu=(0,F^{i0}),\\
    &\B^\mu = G^{\mu\nu}u_\nu=(0,G^{i0}).
\end{align}

\subsubsection{Exact Solutions}
\label{sec:bjorkensolutions}
The longitudinal electric sector is the only one that contains the electric charge density as a source. Integrating Eq.~\eqref{eq:f032} with respect to $\tau$ gives
\begin{equation}
    F^{30}=\frac{f(\eta_S)}{\tau},
    \label{eq:f03bjorken}
\end{equation}
where $f$ is an arbitrary differentiable function. Substituting this expression into Gauss's law, Eq.~\eqref{eq:f031}, fixes the electric charge density,
\begin{equation}
    \mu_0 n_Q=\frac{1}{\tau}\frac{\partial f}{\partial\eta_S}.
    \label{eq:electricmagn}
\end{equation}
The charge conservation equation~\eqref{eq:continuitybjorken} is automatically satisfied. Hence, any non-constant $f$ yields a consistent finite-charge configuration wherever its derivative is nonzero. The freedom in choosing $f$ allows one to construct benchmarks with different rapidity profiles of the electric field and charge density.

The remaining sectors are source free and are not fixed by this choice. For simplicity, we consider a configuration in which the transverse electric field and the longitudinal magnetic field vanish, $F^{10}=F^{20}=G^{30}=0$. In this case the transverse Maxwell equations require both $\partial_\tau(\tau G^{0i})=0$ and $\partial_{\eta_S}G^{0i}=0$ for $i=1,2$. Thus,
\begin{align}
    &G^{01}=\frac{f_1}{\tau},\\
    &G^{02}=\frac{f_2}{\tau},
\end{align}
where $f_1$ and $f_2$ are constants. The resulting configuration consists of a longitudinal electric field sourced by the electric charge density and a transverse magnetic field. If $f$ is constant, the electric charge density vanishes, although a source-free longitudinal electric field may remain.

\subsection{Solutions for Gubser Flow}

Gubser flow~\cite{gubser2010symmetry,Gubser:2010ui} 
generalizes Bjorken flow by incorporating transverse expansion
while retaining longitudinal boost invariance and reflection 
symmetry in space-rapidity. This is achieved by replacing 
the transverse translational and rotational symmetry group 
of Bjorken flow, $\mathrm{ISO}(2)$, with the conformal symmetry 
group $\mathrm{SO}(3)_q$, whose generators include azimuthal 
rotations and combinations of transverse translations and 
special conformal transformations. The resulting symmetry 
group is $\mathrm{SO}(3)_q \times \mathrm{SO}(1,1) 
\times \mathbb{Z}_2$.

These symmetries become manifest upon performing a change 
of coordinates and a Weyl rescaling~\cite{Gubser:2010ui}, 
which map the expanding fluid in Minkowski spacetime onto 
a fluid at rest in $dS_3\times\mathbb{R}$. In this 
representation, the symmetries of Gubser flow reduce the 
hydrodynamic equations to ordinary differential equations.

The extension of Gubser flow to Israel--Stewart theory
was first obtained in Ref.~\cite{PhysRevC.91.014903} and has
since been employed as a nontrivial benchmark for several
numerical implementations of relativistic viscous 
hydrodynamics~\cite{Becattini:2015ska,Pang:2014ipa,Okamoto:2017ukz,
Bazow:2016yra,Ingles:2025yrv}. In contrast to Bjorken flow, Gubser flow involves simultaneous longitudinal and transverse expansion, nonvanishing fluid acceleration, and nontrivial spatial profiles of the thermodynamic quantities and shear-stress tensor. It therefore provides a considerably more stringent test of the numerical
implementation of relativistic viscous hydrodynamics. As we shall see, the representation of Gubser flow in $dS_3\times\mathbb{R}$ also considerably simplifies the derivation of exact solutions of Maxwell's equations in the presence of nonvanishing electric charge densities.

Introducing $r=\sqrt{x^2+y^2}$, we define the coordinates $\hat x^\mu=(\rho,\theta,\phi,\eta_S)$ through the mapping
\begin{align}
    &\sinh \rho =- \frac{1-(q\tau)^2+(qr)^2}{2q\tau}, \label{eq:rhocoordinate}\\
    &\tan \theta = \frac{2qr}{1+(q\tau)^2-(qr)^2},\\
    &g_{\mu \nu} = \tau^2\text{diag}(1, - \cosh^2\rho, -\sin^2 \theta\cosh^2\rho, -1),
\end{align}
where $q>0$ is an inverse length scale that sets the transverse size of the system. Under a Weyl rescaling, denoted by hatted quantities, the metric transforms as $d\hat s^2=ds^2/\tau^2$ and $\hat g_{\mu\nu}=g_{\mu\nu}/\tau^2$. The resulting metric and its determinant are
\begin{align}
    & d \hat s^2 = d \rho^2 - \cosh^2\rho d \theta^2 -\sin^2 \theta\cosh^2\rho d \phi^2 -  d\eta_S^2,\\
    &\hat g_{\mu \nu} = \text{diag}(1, - \cosh^2\rho, -\sin^2 \theta\cosh^2\rho, -1), \\
    &\sqrt{-\hat g} = \sin \theta \cosh^2\rho,
\end{align}
In these coordinates, the symmetries of Gubser flow imply that the fluid is static,
\begin{align}
    &\hat u_\mu = (1, 0, 0, 0),\label{eq:ugubser}\\
    &\hat D \hat u^\mu = 0,\\
    &\frac{\partial}{\partial \theta} = \frac{\partial}{\partial \phi} = \frac{\partial}{\partial \eta_S} = 0.
\end{align}
Since Maxwell's equations are conformally invariant in four-dimensional spacetime, their form remains unchanged under a Weyl rescaling; therefore, we can solve Maxwell's equations on $dS_3\times\mathbb{R}$, where the Gubser velocity field takes the simple form given in Eq.~\eqref{eq:ugubser}.

The physical fields in cylindrical Milne coordinates $x^\mu=(\tau,r,\phi,\eta_S)$ are recovered by combining the inverse Weyl rescaling with the tensor transformation law. The transformations relevant here are
\begin{align}
    &u_\mu = \tau \frac{\partial \hat x^\nu}{\partial x^\mu} \hat u_\nu, \label{eq:gubser4vel}\\
    &T = \frac{\hat T}{\tau}, \\ 
    &\pi_{\mu \nu} = \frac{\partial \hat x^\alpha}{\partial x^\mu}\frac{\partial \hat x^\beta}{\partial x^\nu}\frac{\hat\pi_{\alpha \beta}}{\tau^2}, \\
    &F_{\mu \nu} = \frac{\partial \hat x^\alpha}{\partial x^\mu}\frac{\partial \hat x^\beta}{\partial x^\nu} \hat F_{\alpha \beta}, \\
    &G_{\mu \nu} = \frac{\partial \hat x^\alpha}{\partial x^\mu}\frac{\partial \hat x^\beta}{\partial x^\nu} \hat G_{\alpha \beta}, \\
    &n_Q = \frac{\hat n_Q}{\tau^3}.
\end{align}
where $T$ is the temperature. The Jacobian for the transformation to Cartesian Milne coordinates is given in Appendix~\ref{app:gubser_to_cartesian_milne}. 

The conformal hydrodynamic background is obtained by solving
\begin{equation}
    d_\mu T_H^{\mu\nu}=0.
\end{equation}
Since the fluid is conformal, it is described by the equation of state, $\epsilon=3P$, and has a vanishing bulk viscous pressure, $\Pi=0$. Shear viscosity,
on the other hand, is compatible with conformal symmetry
and will be included in our numerical calculations.
The corresponding hydrodynamic solutions are obtained by solving the Israel--Stewart equations in the Weyl-rescaled spacetime \cite{Marrochio:2013wla}, where the symmetries of Gubser
flow reduce the equations of motion to ordinary
differential equations in $\rho$, as discussed in
Appendix~\ref{app:semi_analytical_solutions}.

%\textcolor{red}{We note that, in the absence of charge diffusion, the hydrodynamic background enters Maxwell's equations only through the four-velocity appearing in the electric current, $J_Q^\mu=n_Q u^\mu$. The electromagnetic solutions derived below are therefore independent of the particular solution of the viscous hydrodynamic equations and apply equally to ideal and viscous Gubser flows.} \VF{Isso vale igual para bjorken.}

\subsubsection{Partial Differential Equations}
\label{sec:gubserdiscuss}
In de Sitter coordinates the prescribed velocity is given by Eq.~\eqref{eq:ugubser}. Using the corresponding metric determinant, charge conservation becomes
\begin{equation}
    \partial_\rho\!\left(\cosh^2\rho\,\hat n_Q\right)=0\label{eq:continuitygubser}.
\end{equation}
We retain azimuthal symmetry and longitudinal boost invariance in the electromagnetic sector but allow dependence on the polar angle $\theta$. Gauss's law then takes the form
\begin{equation}
    \mu_0\hat n_Q=
    \frac{1}{\sin\theta}\partial_\theta\!\left(\sin\theta\,\hat F^{10}\right).\label{eq:f011gub}
\end{equation}
Gubser symmetry requires invariance under rotations on the two-sphere parametrized by $\theta$ and $\phi$. As can be seen from Gauss's law, a nonvanishing electric charge density
requires us to relax this symmetry in the electromagnetic
sector. Here, we allow the electromagnetic fields and the
charge density to depend on $\theta$, while preserving
azimuthal symmetry and longitudinal boost invariance.

As in the Bjorken case, we express the spatial components of the field tensors using the duality relation~\eqref{eq:dualhodge}. The relevant relations are

\begin{align}
    &\hat F^{12}=-\frac{\hat G^{03}}{\cosh^2\rho\,\sin\theta},\\
    &\hat F^{13}=\sin\theta\,\hat G^{02},\\
    &\hat G^{12}=\frac{\hat F^{03}}{\cosh^2\rho\,\sin\theta},\\
    &\hat G^{13}=-\sin\theta\,\hat F^{02}.
\end{align}
The remaining relations are $\hat F^{23}=-\hat G^{01}/\sin\theta$ and $\hat G^{23}=\hat F^{01}/\sin\theta$. Substitution into Maxwell's equations yields four independent sectors. For the polar electric component $\hat F^{10}=-\hat F^{01}$, Gauss's law~\eqref{eq:f011gub} is supplemented by
\begin{equation}
    \partial_\rho\!\left(\cosh^2\rho\,\hat F^{10}\right)=0.\label{eq:f012gub}
\end{equation}
For $\hat G^{10}=-\hat G^{01}$,
\begin{align}
    &\partial_\theta\!\left(\sin\theta\,\hat G^{10}\right)=0,\\
    &\partial_\rho\!\left(\cosh^2\rho\,\hat G^{10}\right)=0,
\end{align}
while for $\hat F^{20}=-\hat F^{02}$ and $\hat G^{30}=-\hat G^{03}$,
\begin{align}
    &\sin\theta\,\partial_\rho\!\left(\cosh^2\rho\,\hat F^{02}\right)-\partial_\theta\hat G^{03}=0,\\
    &\sin\theta\,\partial_\rho\!\left(\cosh^2\rho\,\hat G^{03}\right)
    -\cosh^2\rho\,\partial_\theta\!\left(\sin^2\theta\,\hat F^{02}\right)=0,
\end{align}
and, finally, for $\hat G^{20}=-\hat G^{02}$ and $\hat F^{30}=-\hat F^{03}$,
\begin{align}
    &\sin\theta\,\partial_\rho\!\left(\cosh^2\rho\,\hat F^{03}\right)
    +\cosh^2\rho\,\partial_\theta\!\left(\sin^2\theta\,\hat G^{02}\right)=0,\\
    &\sin\theta\,\partial_\rho\!\left(\cosh^2\rho\,\hat G^{02}\right)
    +\partial_\theta\hat F^{03}=0.
\end{align}
In the static de Sitter frame, the comoving fields are again given directly by the temporal components of the field tensors,
\begin{align}
    &\hat E^\mu=\hat F^{\mu\nu}\hat u_\nu=(0,\hat F^{i0}),\\
    &\hat B^\mu=\hat G^{\mu\nu}\hat u_\nu=(0,\hat G^{i0}).
\end{align}
\subsubsection{Exact Solutions}

\label{sec:gubsersolutions}

The polar electric field $\hat F^{10}$ plays the same role in the Gubser construction as the longitudinal electric field in the Bjorken case. Integrating Eq.~\eqref{eq:f012gub} gives
\begin{equation}
    \hat F^{10}=\frac{g(\theta)}{\cosh^2\rho},
    \label{eq:f01gubser}
\end{equation}
where $g(\theta)$ is an arbitrary function. Gauss's law then determines the electric charge density,
\begin{equation}
    \mu_0\hat n_Q=
    \frac{1}{\sin\theta\cosh^2\rho}
    \partial_\theta\!\left(\sin\theta\,g(\theta)\right).
    \label{eq:electricgubs}
\end{equation}
This expression automatically satisfies Eq.~\eqref{eq:continuitygubser}. However, unlike in the Bjorken solution, the spatial profile cannot be chosen arbitrarily. The angular dependence must ensure regularity at the poles of the spherical coordinate system, where $\sin\theta=0$. For example, although choosing $g(\theta)\propto1/\sin\theta$ would make the angular divergence vanish away from the poles, this choice is not physically admissible because it introduces a singularity at the poles.

A simple choice satisfying these requirements is
\begin{equation}
    g(\theta)=a\sin\theta,
    \label{eq:ggubser}
\end{equation}
where $a$ is a constant. In this case,
\begin{equation}
    \mu_0\hat n_Q=2a\frac{\cos\theta}{\cosh^2\rho}.
    \label{eq:densitysolgub}
\end{equation}
The electric charge density changes sign at $\theta=\pi/2$.
More generally, Gauss's law implies that the net charge
on a complete two-sphere at fixed $\rho$ vanishes for
any regular choice of $g(\theta)$, since
$[\sin\theta\,g(\theta)]_0^\pi=0$.
This does not necessarily imply a vanishing net charge
on a constant-$\tau$ hypersurface in Milne coordinates.

The other Maxwell sectors are independent of the polar electric field and can be used to construct different electromagnetic configurations with the same charge density. Consider first imposing $\hat F^{02}=\hat G^{10}=\hat G^{20}=0$. The equations for the longitudinal components then imply
\begin{align}
    &\hat F^{03}=\frac{a_3}{\cosh^2\rho},\\
    &\hat G^{03}=\frac{g_3}{\cosh^2\rho},
\end{align}
where $a_3$ and $g_3$ are constants. In the benchmark test performed below we further set $a_3=0$, obtaining a radial comoving electric field and a longitudinal comoving magnetic field after transforming back to Milne coordinates. %Although the polar coordinate $\theta$ has no direct interpretation as a radial distance, the mapping in Eq.~\eqref{eq:rhocoordinate} relates its variation to the radial structure of the Milne solution. Finally, Eq.~\eqref{eq:electricgubs} shows that the only regular choice of polar electric field with identically vanishing charge density is $g(\theta)=0$. The longitudinal source-free fields, however, can remain nonzero. 

\section{Numerical Implementation}

\label{sec:numericalimplementation}

We implement the viscous relativistic hydrodynamic equations coupled to Maxwell's equations in a $(3+1)$-dimensional code written in \texttt{C++}, using Milne coordinates and the Smoothed Particle Hydrodynamics (SPH) method. Originally introduced in astrophysics~\cite{Monaghan2005,gingold1977smoothed}, SPH has been extensively employed in a variety of astrophysical applications, including cosmological simulations of galaxy formation \cite{calderon2026}, as well as relativistic hydrodynamic simulations of compact-object environments and stellar tidal disruption events \cite{frontiere2025,10.1093/mnras/stz111}. Beyond astrophysics, SPH has also been widely adopted in heavy-ion collision simulations, including SPheRIO~\cite{aguiar2001smoothed,osada2001event,hama2005topics}, v-USPhydro~\cite{noronha2013bulk,PhysRevC.90.034907}, and CCAKE~\cite{plumberg2025conservation,pala2025nuclearconfectionery,Ingles:2025yrv}.

In contrast to the grid-based Eulerian methods widely
employed in relativistic hydrodynamic simulations of
heavy-ion collisions~\cite{Rischke1995SHASTA,
Song2008VISH,Molnar2010SHASTA,Schenke2010MUSIC,
Schenke2011MUSIC,Paquet:2015lta,DelZanna2013ECHO,Bazow:2016yra},
including implementations of relativistic
magnetohydrodynamics~\cite{Inghirami:2016iru,
Nakamura:2022wqr}, SPH represents the fluid by
interpolation points that move with the local fluid
velocity. The motion of these points incorporates the advection of the fluid, while the kernel interpolation provides the spatial gradients needed in the equations of motion. In the present application, an additional challenge is to evolve the electromagnetic fields, which propagate relative to the fluid, using this same set of moving interpolation points. We describe below the SPH representation and the reduction of the coupled system to ordinary differential equations.

\subsection{Smoothed Particle Hydrodynamics}

Consider a quantity $A$ defined on a spacelike hypersurface of constant coordinate time $x^0$, with spatial coordinates $\mathbf{x}=(x^1,x^2,x^3)$, not necessarily Cartesian. To construct the SPH representation we introduce an auxiliary reference density $\sigma$, defined as the density of a conserved weight $\nu$ in the local rest frame of the fluid, $\sigma=\nu/V$, where $V$ is the corresponding proper volume. The reference density is not the physical electric charge density and can be chosen independently of it. Its continuity equation reads
\begin{equation}
    d_\mu(\sigma u^\mu)=\frac{1}{\sqrt{-g}}\partial_\mu(\sigma^*v^\mu)=0,
\end{equation}
where
\begin{align}
    &\sigma^*=\sqrt{-g}\,u^0\sigma,\\
    &v^\mu=\frac{u^\mu}{u^0}=\frac{dx^\mu}{dx^0}.
\end{align}
Thus $\sigma^*$ is a density with respect to the spatial coordinate volume. In the absence of charge diffusion, the electric charge obeys an analogous continuity equation. Consequently $D(n_Q/\sigma)=0$ wherever $\sigma\ne0$. This illustrates why a Lagrangian description is particularly natural for the convective current, even though the Maxwell fields themselves do not simply move with the fluid.

We introduce a smoothing kernel $W(\mathbf{x},h)$ with smoothing length $h$, normalized with respect to the coordinate volume and approaching a spatial delta function as $h\to0$,
\begin{align}
    &\int d^3x\,W(\mathbf{x},h)=1,\\
    &\lim_{h\to0}W(\mathbf{x},h)=\delta^{(3)}(\mathbf{x}).
\end{align}
In the discrete representation the fluid is described by $N$ interpolation points, or SPH particles. Each particle carries a fixed weight $\nu_j$ and the local values of the dynamical fields. Its coordinate volume is represented by $\nu_j/\sigma_j^*$. The value of a scalar or tensor component $A$ at the position $\mathbf{x}_i$ is approximated by
\begin{equation}
    A_i=\sum_{j=1}^N\frac{\nu_j}{\sigma_j^*}A_jW_{ij},
\end{equation}
where $A_j=A(\mathbf{x}_j)$ and $W_{ij}=W(\mathbf{x}_i-\mathbf{x}_j,h)$. Spatial derivatives can be computed by differentiating the kernel,
\begin{equation}
    \partial_k A_i=\sum_{j=1}^N\frac{\nu_j}{\sigma_j^*}A_j\partial_k W_{ij}.
\end{equation}
Applying the interpolation to the reference density itself gives
\begin{equation}
    \sigma_i^*=\sum_{j=1}^N\nu_jW_{ij}.
\end{equation}
As the positions of the SPH particles evolve, this expression reconstructs the reference density on the new hypersurface. These relations supply the spatial derivatives entering the hydrodynamic and electromagnetic equations. The remaining task is to obtain the time derivatives of the dynamical variables along each particle trajectory.

\subsection{Equations of Motion}

The conservation and relaxation equations contain comoving derivatives of several dynamical variables, which must be determined simultaneously. We organize the hydrodynamic equations by expressing these derivatives as linear functions of the four-acceleration $Du^\mu$. For a dynamical tensor $A^{\alpha_1\cdots\alpha_n}$ this takes the schematic form
\begin{equation}
    DA^{\alpha_1\cdots\alpha_n}=(M_A)^{\alpha_1\cdots\alpha_n}{}_{\beta}Du^\beta+(F_A)^{\alpha_1\cdots\alpha_n},
\end{equation}
where the coefficients depend on the local fields and their spatial derivatives. Substituting such expressions into the momentum equation yields a linear system for the four-acceleration,
\begin{equation}
    M^\alpha{}_{\beta}Du^\beta=F^\alpha.
\end{equation}
Solving this system, with the normalization constraint $u_\alpha Du^\alpha=0$, determines the independent acceleration components and hence the comoving derivatives of the remaining hydrodynamic fields.

For the electromagnetic sector, the Maxwell's equations, together with the differentiated orthogonality conditions $u_\mu\E^\mu=u_\mu\B^\mu=0$, form a closed linear system for the comoving derivatives $D\E^\mu$ and $D\B^\mu$. Since the electric and magnetic four-vectors are defined in the local fluid rest frame, their comoving derivatives also involve the fluid four-acceleration, which must therefore be determined beforehand. The temporal components of Maxwell's equations act as constraints on the electromagnetic fields and charge distribution, rather than providing independent evolution equations.

Finally, the comoving covariant derivatives are converted into ordinary coordinate-time derivatives along the SPH trajectories by accounting for the Christoffel symbols. This procedure closes the system of ordinary differential equations. The algebraic reduction, including the inversion in the electromagnetic sector, is described in Appendix~\ref{app:numericaleom}.

\section{Numerical Benchmarks}\label{sec:benchmarks}

We now employ the analytical solutions derived in
Sec.~\ref{sec:exactsolutions} to validate the numerical
implementation of relativistic viscous hydrodynamics coupled to Maxwell's equations in the hydrodynamic code described in Sec.~\ref{sec:numericalimplementation}.

We consider two benchmarks of increasing complexity.
The first is based on Bjorken flow and tests the ability
of the code to describe the longitudinal expansion of
a relativistic fluid in the presence of both shear and
bulk viscosity, together with the evolution of electric
and magnetic fields. The second is based on the Gubser flow, which additionally incorporates transverse expansion and provides a considerably more rigorous test of the numerical implementation, involving spatially varying hydrodynamic and electromagnetic fields in the presence of shear viscosity.

In both cases, we simultaneously evolve the viscous
hydrodynamic equations, the electric charge conservation
equation, and Maxwell's equations. To enable a direct
comparison with the reference solutions, we neglect the
electromagnetic force in the fluid equations of motion
and set $V_Q^\mu=0$, while retaining the electric current
as a source of Maxwell's equations. These tests validate the hydrodynamic and electromagnetic sectors, as well as the evolution of electromagnetic fields generated by the charge currents of the expanding relativistic fluid. 

We use the following equation of state in both tests,
\begin{align}
    &\epsilon = 3P = \frac{g\pi^2}{30}T^4,\\
    &s = \frac{2g\pi^2}{45}T^3,\\
    &g = 2(N_c^2-1)+\frac{7}{2}N_cN_f,
\end{align}
where $g$ is the effective degeneracy factor, $N_c=3$ is the number of colors, and $N_f=5$ is the number of quark flavors considered. The conformal Gubser solution requires this equation of state together with conformal transport. For Bjorken flow we use the same equation of state, but allow nonzero bulk viscosity as a phenomenological nonconformal transport coefficient, since the Bjorken flow itself does not rely on conformality. In both tests $P$ is taken to be independent of $n_Q$. The value adopted for $\mu_0$ is explained in Appendix \ref{app:units}.

\begin{figure*}[!htpb]
    \centering
    \includegraphics[width=0.497\textwidth]{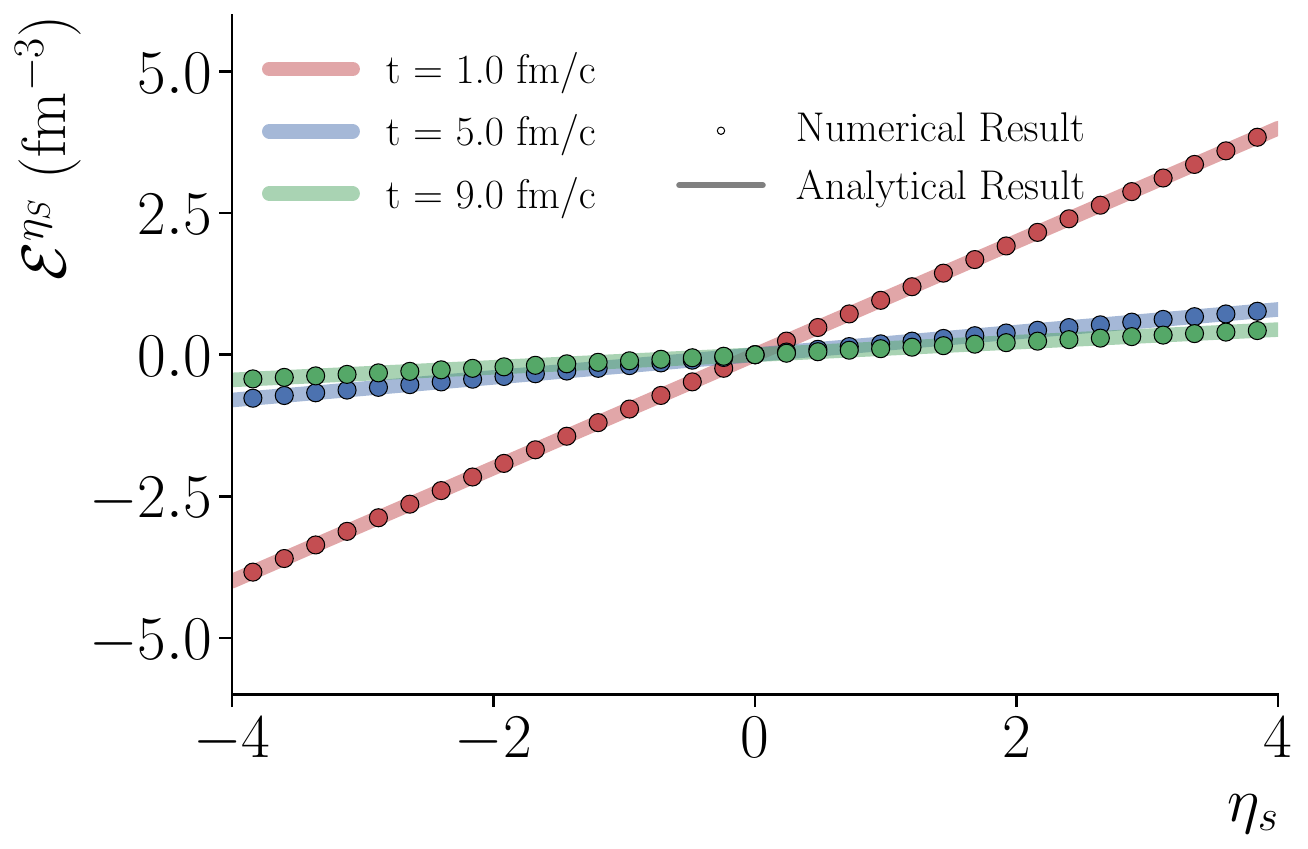}
    \includegraphics[width=0.497\textwidth]{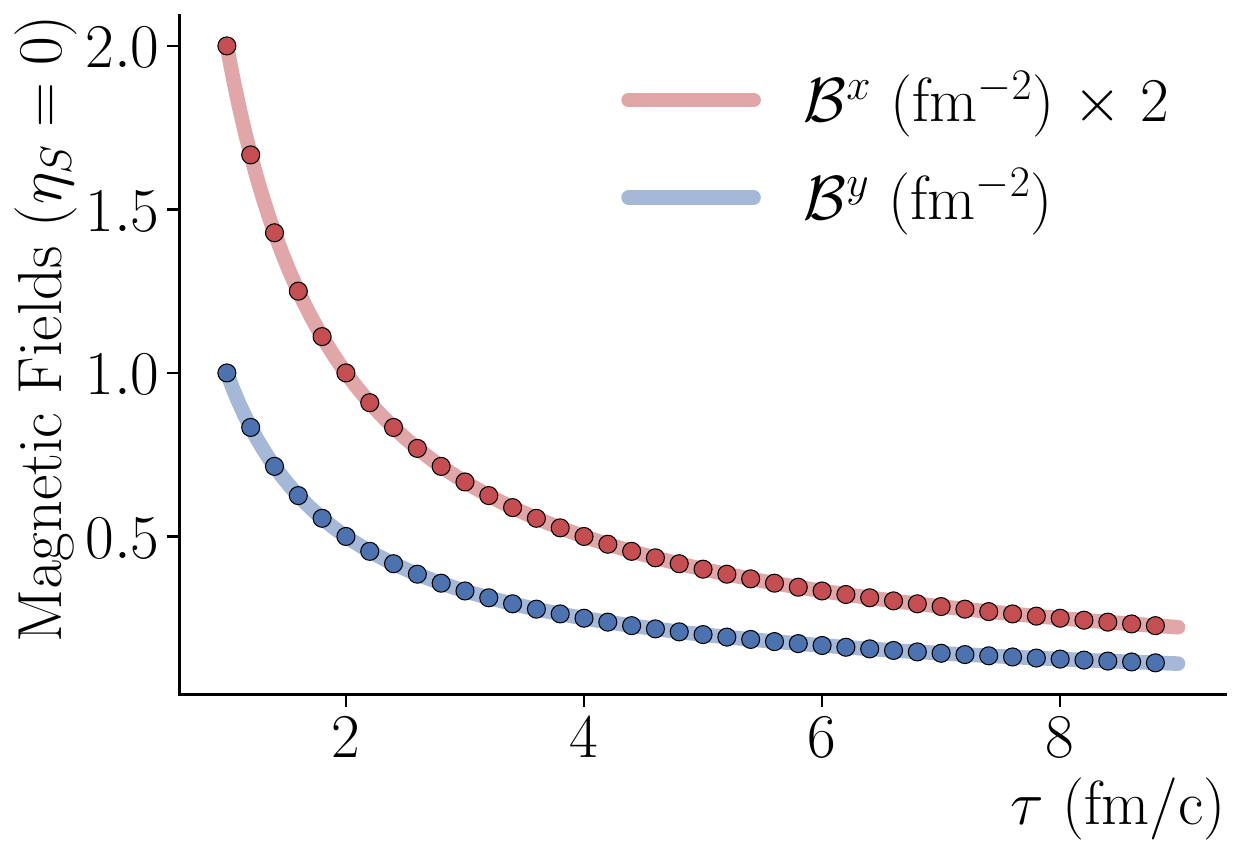}\\
    \includegraphics[width=0.497\textwidth]{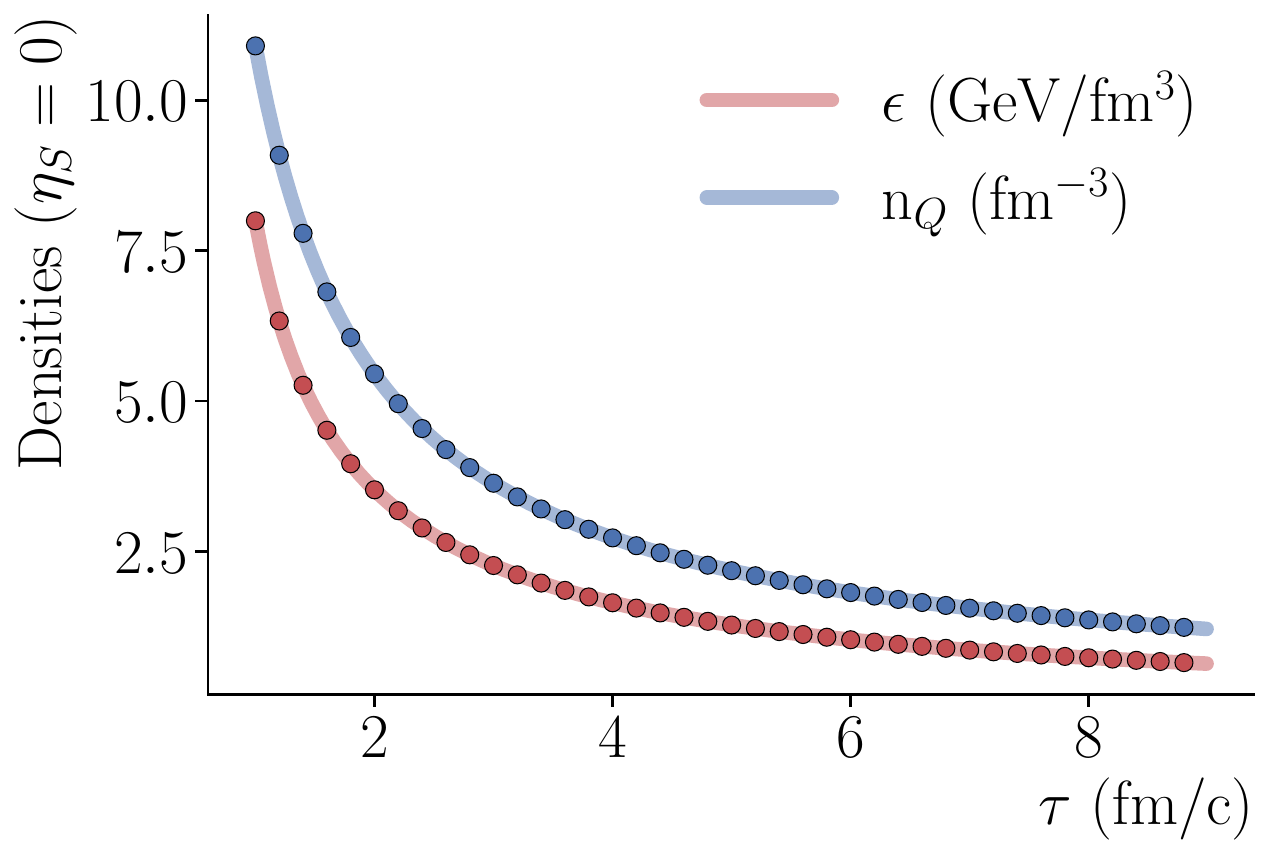}
    \includegraphics[width=0.497\textwidth]{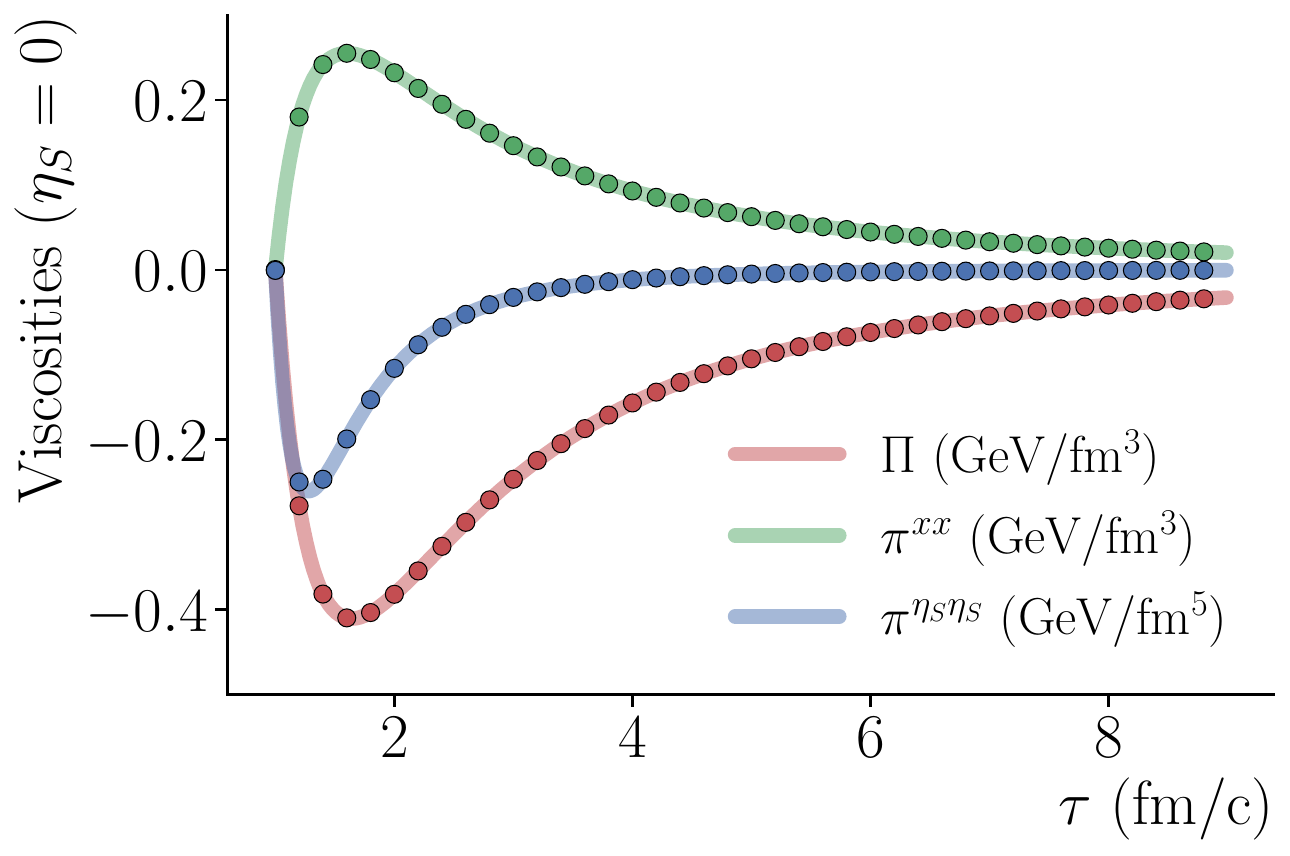}
    \caption{Hydrodynamic and electromagnetic evolution on a Bjorken-flow background. Filled circles denote SPH results and solid curves denote the analytical electromagnetic and semi-analytical hydrodynamic solutions. The rapidity dependence of the longitudinal electric field $\E^{\eta_S}$ is also shown.}
    \label{fig:hydrobjorken}
\end{figure*} 

\subsection{Bjorken Flow}

We consider the specific solution of Eq.~(\ref{eq:f03bjorken}) by setting $f(\eta_S)=f_0\eta_S$, with $f_0=1~\mathrm{fm}^{-2}$. The amplitude $f_0$ carries the dimensions of an electric field. This choice leads to
\begin{equation}
    F^{30} = \frac{f_0\eta_S}{\tau},
\end{equation}
and therefore the electric charge density obtained from Eq.~(\ref{eq:electricmagn}) becomes
\begin{equation}
    \mu_0 n_Q = \frac{f_0}{\tau}.
\end{equation}
For the magnetic part, we impose
\begin{align}
    &G^{10}=G^{20}=\frac{b_0}{\tau},\\
    &b_0=1~\mathrm{fm}^{-1}.
\end{align}
In this setup, since \(\E^i=F^{i0}\) and \(\B^i=G^{i0}\), we directly express the solutions in terms of the comoving electric and magnetic fields.

For the hydrodynamic evolution, we adopt the following shear and bulk viscosities and relaxation times:

\begin{align}
    &\frac{\zeta }{s} = 0.2,\\
    &\tau_\Pi = 5\frac{\zeta}{\epsilon+P},\\
    &\frac{\eta }{s} = 0.2,\\
    &\tau_\pi = 5\frac{\eta}{\epsilon+P}.
\end{align}

Before discussing the numerical results, it is useful to examine the time and rapidity dependence of the analytical electromagnetic solution. The electric charge density is not an independent profile but is fixed by Gauss's law through the rapidity derivative of the longitudinal electric field. For this choice of $f$, the electric charge density is uniform in rapidity and decreases as \(1/\tau\). This is the expected dilution of a conserved charge in a purely longitudinally expanding system: the charge per unit rapidity and transverse area is conserved while the longitudinal volume element grows linearly with \(\tau\). The longitudinal electric field is odd in space-time rapidity and vanishes at midrapidity. Its space-rapidity component, $\E^{\eta_S}=f_0\eta_S/\tau$, has a rapidity gradient $\partial_{\eta_S}\E^{\eta_S}=f_0/\tau$, as required by Gauss's law. In the local orthonormal frame of a Bjorken fluid element, the longitudinal component is $\E^{\hat{\eta}}=\tau\E^{\eta_S}=f_0\eta_S$ and therefore remains constant along the trajectory of that element. The magnetic components $\B^x$ and $\B^y$ belong to the source-free part of the Maxwell system in this particular configuration. Their \(1/\tau\) decrease reflects the same longitudinal dilution of the field strength by the Bjorken expansion.

\subsubsection*{Numerical Evolution}

Exploiting the transverse symmetry, we distribute the SPH particles uniformly along the space-rapidity direction, from $\eta_S=-6$ to $\eta_S=6$ at the initial time. The numerical parameters are listed in Table~\ref{tab:used-parameters}.
\begin{table}[H]
\centering
\caption{Numerical parameters for the Bjorken-flow benchmark.}
\label{tab:used-parameters}
\begin{tabular}{r|l}
\hline
\hline
\textbf{Parameters} & \textbf{Values}\\
\hline
\hline
Initial Time  & $1$ fm \\
Energy Density Peak & $8$ GeV/fm$^3$\\
Time Step & $0.01$ fm \\
(SPH) Number of SPH Particles  & $10001$\\
(SPH) Smoothing Length $h$ & $0.1$ \\
(SPH) Kernel & Spherical Cubic Spline\\
\hline
\hline
\end{tabular}
\end{table}

Figure~\ref{fig:hydrobjorken} displays the numerical results, represented by symbols, together with the corresponding analytical and semi-analytical solutions, represented by solid curves. We first discuss the evolution of the hydrodynamic variables, shown in the lower panels of the figure.

%Bjorken flow constitutes one of the most fundamental benchmarks for relativistic hydrodynamic simulations. Although the fluid acceleration vanishes and the hydrodynamic equations reduce to ordinary differential equations in proper time, the longitudinal expansion generates nonvanishing bulk viscous pressure and shear-stress tensor components. Their evolution directly affects the rate at which the energy density decreases.

As can be seen in the lower-left panel of
Fig.~\ref{fig:hydrobjorken}, the numerical solution
accurately reproduces the dilution of the energy density
throughout the entire time interval considered.
Furthermore, the lower-right panel demonstrates that
the code accurately describes the evolution of the
dissipative currents. Starting from vanishing initial
values, these quantities rapidly develop in response to
the longitudinal expansion, reaching their largest
magnitudes at early times and subsequently decreasing
as the system expands and cools. The agreement observed
during this initial transient regime is particularly
relevant, since it tests the implementation of the
relaxation dynamics characteristic of Israel-Stewart
theory. The numerical results thus reproduce both the
longitudinal expansion of the fluid and the dynamical
effects of shear and bulk viscosity.

We now turn to the electromagnetic sector, shown in the upper panels and in the lower-left panel. The electric charge density, displayed together with the energy density in the lower-left panel, follows the $1/\tau$ dependence characteristic of a conserved charge transported by a Bjorken-expanding fluid. Unlike the energy density, its evolution is
determined entirely by the expansion rate and is not directly affected by viscous stresses.

The upper-left panel displays the longitudinal electric
field as a function of space-rapidity at three
different proper times. The numerical results reproduce
both its linear dependence on $\eta_S$ and the
$1/\tau$ decrease of its slope. %In particular, the code must correctly evaluate the rapidity gradient of the electric field associated with the nonvanishing electric charge density. We recall that the decrease of the Milne component $\E^{\eta_S}$ does not correspond to a decrease of the physical longitudinal electric field measured by a comoving observer. 
Finally, the upper-right panel displays the evolution of the transverse magnetic field components. In the particular electromagnetic configuration considered here, these components belong to the source-free sector of Maxwell's equations and decrease as $1/\tau$. Their evolution is also accurately reproduced by the numerical simulation.

The excellent agreement observed for all quantities shown in Fig.~\ref{fig:hydrobjorken} provides a first validation of our numerical code. In particular, it demonstrates that the code can simultaneously describe the relaxation dynamics of a viscous relativistic fluid, the transport of electric charge, and the evolution of electromagnetic fields in Milne coordinates.

\begin{figure*}[!htbp]
    \centering
    \includegraphics[width=0.329\textwidth]{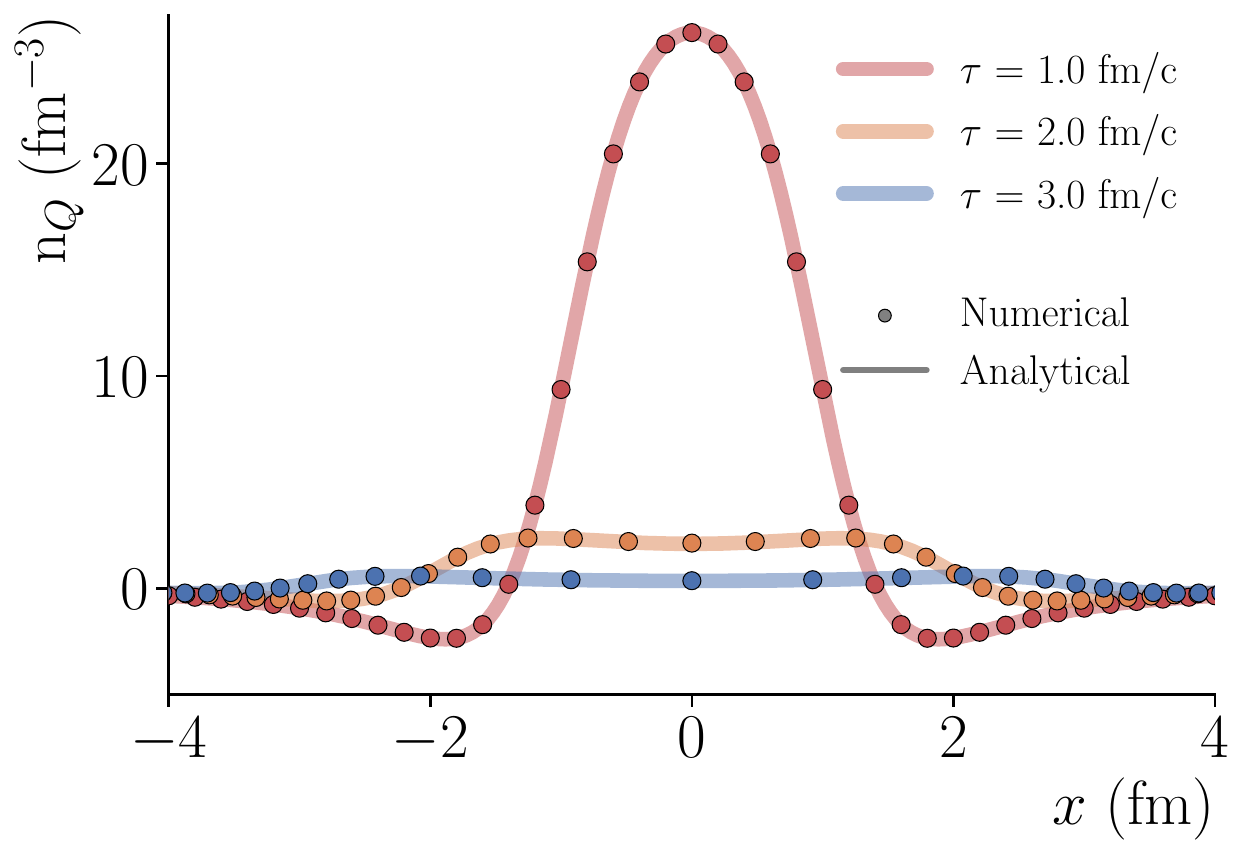}
    \includegraphics[width=0.329\textwidth]{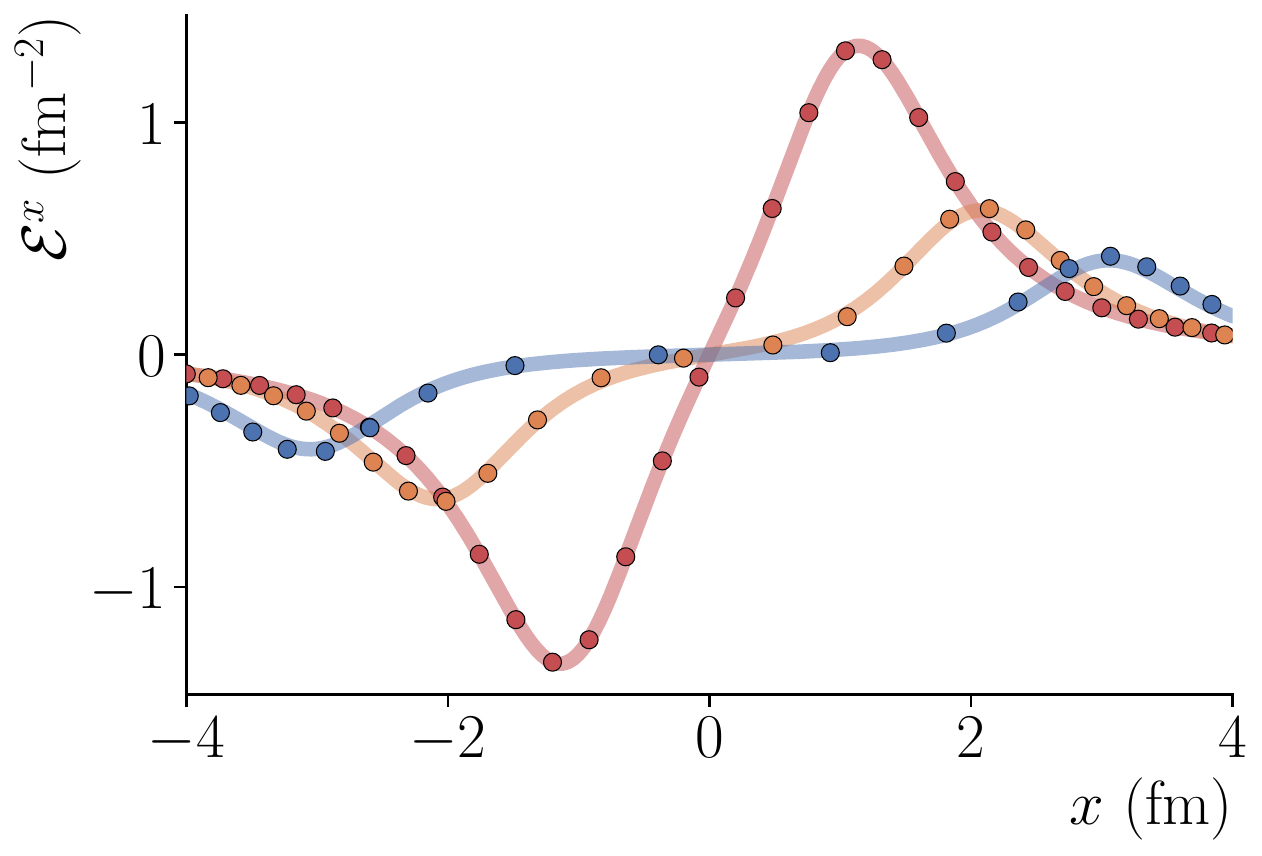}
    \includegraphics[width=0.329\textwidth]{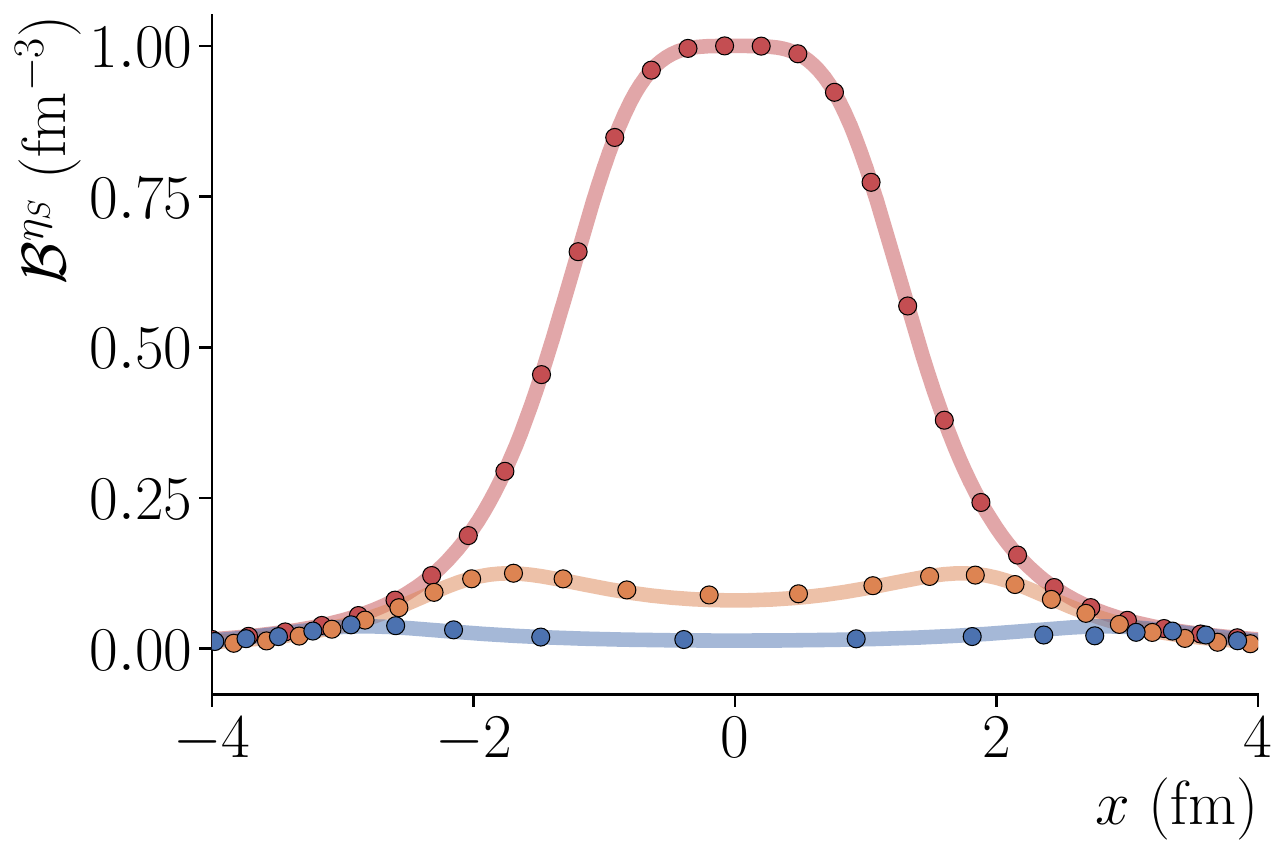}\\
    \includegraphics[width=0.329\textwidth]{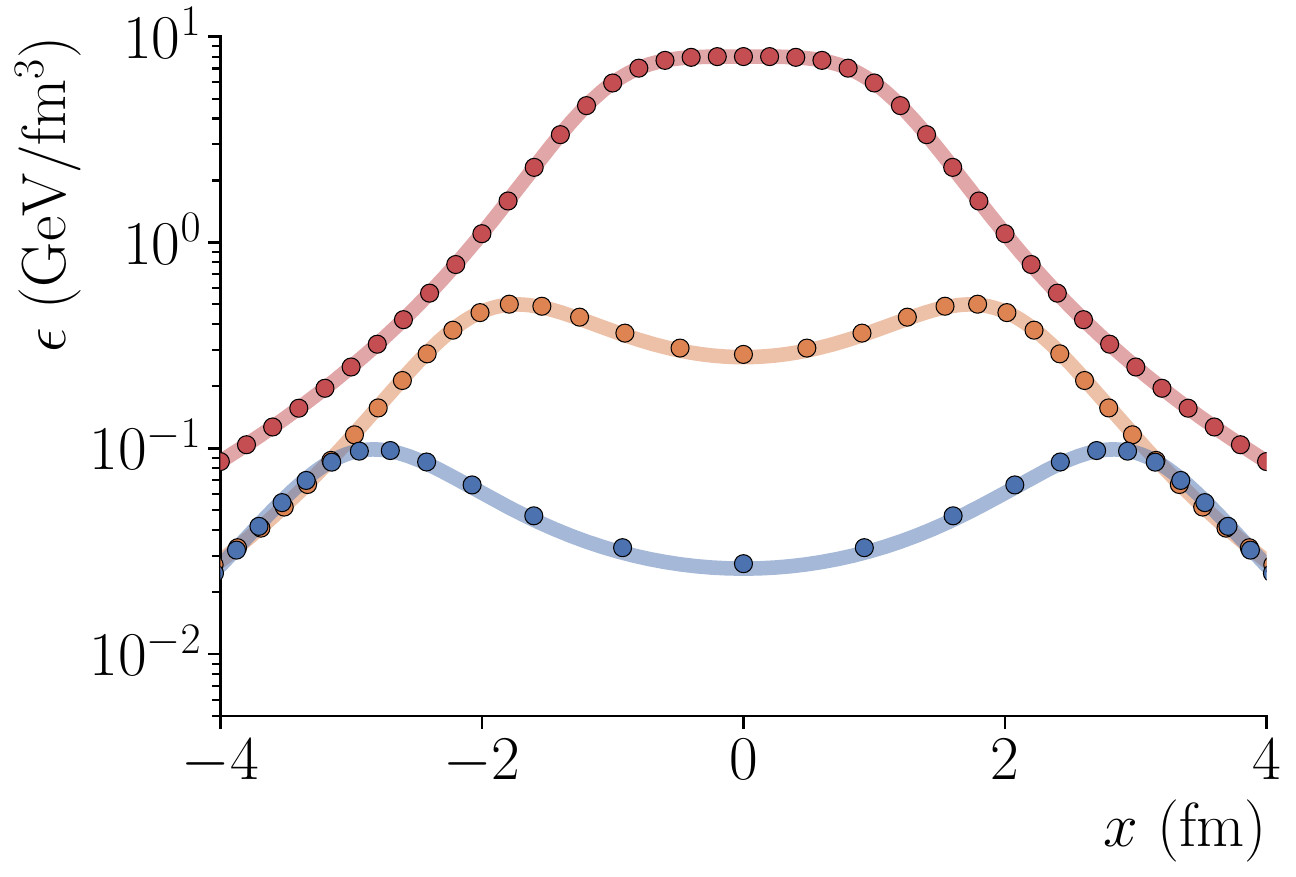}
    \includegraphics[width=0.329\textwidth]{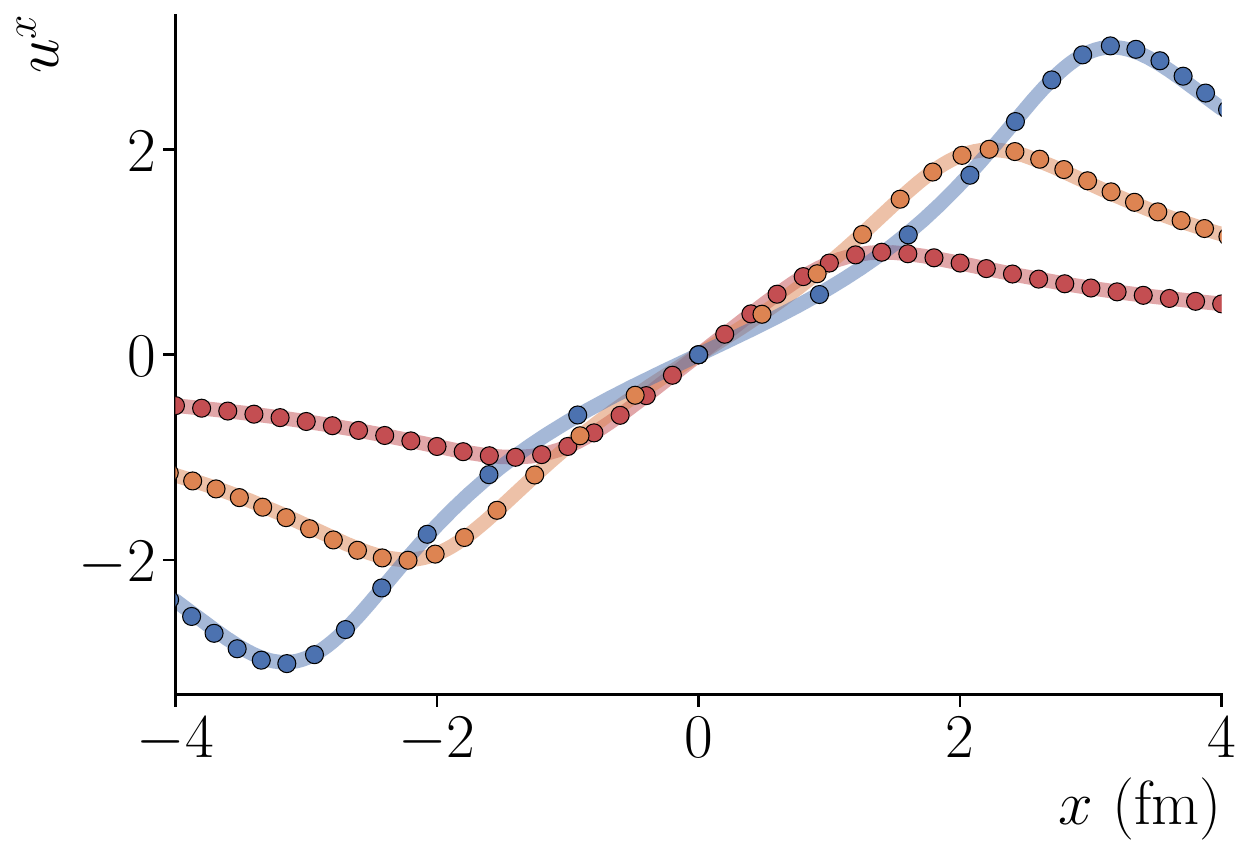}
    \includegraphics[width=0.329\textwidth]{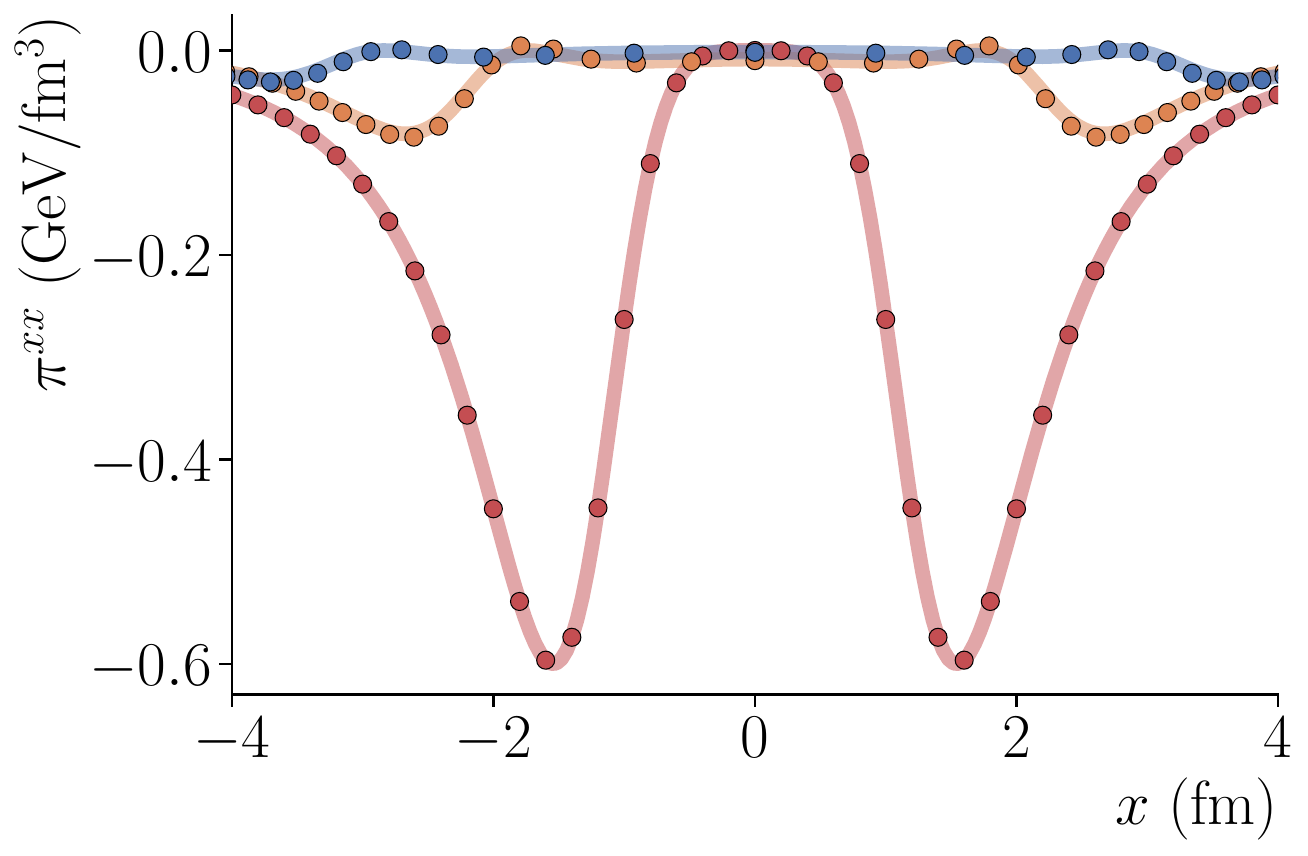}
    \caption{Hydrodynamic and electromagnetic profiles along the $x$-axis at different proper times on the Gubser-flow background. Filled circles denote SPH results and solid curves denote the analytical electromagnetic and semi-analytical hydrodynamic solutions.}
    \label{fig:hydrogubser}
\end{figure*}

\subsection{Gubser Flow}
Using the configuration with a longitudinal magnetic field and a nonvanishing transverse electric field, we arbitrarily set $a=6/5$ in Eqs.~\eqref{eq:f01gubser}, \eqref{eq:ggubser}, and \eqref{eq:densitysolgub}. This gives
\begin{align}
    &\hat F^{10} = \frac{6}{5}\frac{\sin\theta}{\cosh^2\rho},\\
    &\mu_0 \hat n_Q = \frac{12}{5}\frac{\cos\theta}{\cosh^2\rho}.
    \label{eq:configsgub1}
\end{align}
The remaining independent components of the field tensors are set to zero, except for
\begin{align}
    &\hat G^{30} = \frac{1}{\cosh^2\rho}.
    \label{eq:configsgub2}
\end{align}
We transform these fields to Milne coordinates to initialize the numerical evolution and construct the reference profiles. The inverse transverse length scale is set to $q=1~\mathrm{fm}^{-1}$ in Eq.~\eqref{eq:rhocoordinate}.

The conformal hydrodynamic evolution includes shear viscosity, with transport coefficients
\begin{align}
    &\frac{\eta }{s} = 0.2,\\
    &\tau_\pi = 5\frac{\eta}{\epsilon+P}.
\end{align}

In de Sitter coordinates, the choice \(g(\theta)=a\sin\theta\) gives a regular radial electric field, while the electric charge density is proportional to \(\cos\theta/\cosh^2\rho\). The factor $\cos\theta$ determines where the electric charge density changes sign. In Milne coordinates, the surface $\theta=\pi/2$ corresponds to the radius
\begin{equation}
    r_0(\tau)=\sqrt{\tau^2+q^{-2}}.
\end{equation}
For $q=1~\mathrm{fm}^{-1}$ and $\tau=1~\mathrm{fm}/c$, the initial profile therefore crosses zero at $x=\pm\sqrt{2}~\mathrm{fm}$ along the $x$-axis, as seen in Fig.~\ref{fig:hydrogubser}. The solution thus provides an analytical prediction for the outward motion of the boundary between regions of opposite charge density.

The Cartesian component \(\E^x\) shown in Fig.~\ref{fig:hydrogubser} reflects this radial charge structure. Along the \(x\)-axis, it changes sign according to the direction of the radial field and has opposite signs on either side of the origin. Its radial variation is constrained by Gauss's law, which relates the divergence of the field to the charge distribution in the static de Sitter frame. As time increases, the transverse expansion reduces the magnitude of both \(n_Q\) and \(\E^x\), while also changing their spatial profiles over the transverse plane. The longitudinal magnetic field \(\B^{\eta_S}\), on the other hand, is part of the homogeneous Maxwell sector chosen for this benchmark. Its decay is therefore controlled by the Gubser expansion and by the Weyl/Jacobian factors that map the de Sitter solution back to Milne coordinates. %Thus, the Gubser test probes a genuinely multidimensional electromagnetic evolution.: the code must reproduce not only the dilution of the fields but also their nontrivial radial structure.

% \AVG{Vinicius, See if this partial rephrasing of the very last statement in this paragraph is correct: any numerical code employed to solve the Maxwell equations with a background set by the Gubser flow must reproduce not only the dilution of the fields but also their nontrivial radial structure. -- this is to change the begining of the statement, instead of using `any code`}

\subsubsection*{Numerical Evolution}

Using the longitudinal boost invariance property, we distribute the SPH particles uniformly in a square transverse domain, $-4~\mathrm{fm}\le x,y\le4~\mathrm{fm}$, at the initial time. The numerical parameters are listed in Table~\ref{tab:used-parameters-2d}.

\begin{table}[H]
\centering
\small
\caption{Numerical parameters for the Gubser-flow benchmark.}
\label{tab:used-parameters-2d}
\begin{tabular}{r|l}
\hline
\hline
\textbf{Parameters} & \textbf{Values}\\
\hline 
\hline
Initial Time  & $1$ fm \\
Energy Density Peak & $8$ GeV/fm$^3$\\
Time Step & $0.01$ fm \\
(SPH) SPH Particle Number & $201\times 201 = 40401$\\
(SPH) Smoothing Length $h$ & $0.15$ fm\\
(SPH) Kernel & Spherical Cubic Spline \\
\hline
\hline
\end{tabular}
\label{table:parameters}
\end{table}

Figure~\ref{fig:hydrogubser} displays the spatial
profiles of the hydrodynamic and electromagnetic
quantities along the $x$-axis at $\tau=1$, $2$, and $3~\mathrm{fm}/c$. As in the Bjorken benchmark, the symbols correspond to the numerical results, while the solid curves represent the analytical and semi-analytical solutions. The lower panels of Fig.~\ref{fig:hydrogubser}
display the evolution of the energy density $\epsilon$, the
$x$-component of the four-velocity $u^x$, and the
$\pi^{xx}$ component of the shear-stress tensor.
The energy density exhibits a particularly interesting
behavior. At the initial time, its maximum is located
at the origin. As the system expands, the energy
density decreases more rapidly in the central region,
leading to the development of a minimum at the origin
and a maximum at a finite transverse radius. This
structure, which appears as two maxima along the
$x$-axis, is accurately reproduced by the numerical
simulation. We emphasize that the energy density at the origin decreases by more than two orders of
magnitude over the time interval considered, something that is nontrivial to describe from a numerical point of view. The development of this structure is accompanied by a substantial modification of the transverse flow profile. As the system evolves, the magnitude of the transverse four-velocity increases, and its maximum moves toward larger transverse radii. The numerical solution accurately reproduces both the magnitude of the transverse flow and the position of its maximum. Similarly, the evolution of $\pi^{xx}$ involves a nontrivial spatial structure, with pronounced extrema at finite transverse radii whose positions and magnitudes change considerably during the expansion. The close agreement observed for this quantity is particularly relevant, since the evolution of the shear-stress tensor is sensitive to the numerical evaluation of the velocity gradients.

Turning to the electromagnetic sector, in contrast to the Bjorken configuration considered previously, the electric charge density is now spatially inhomogeneous, and the transverse motion of the fluid generates nonvanishing spatial components of the electric current $J_Q^i=n_Q u^i$, since Gubser flow in Milne Coordinates has $u^i \neq 0$. %The Gubser configuration thus provides a more demanding test of the numerical implementation of Maxwell's equations, whose evolution equations now contain nonvanishing source terms.
The upper panels of Fig.~\ref{fig:hydrogubser} display the spatial profiles of the electric charge density $n_Q$, the $x$-component of electric field four-vector $\E^x$, and the longitudinal component of magnetic field four-vector $\B^{\eta_S}$ at different proper times. The charge distribution $n_Q$ consists of a positively charged central region surrounded by a negatively charged region. The transverse expansion reduces the electric charge density and also redistributes the electric charge across the transverse plane. In particular, the radius at which the electric charge density changes sign increases with proper time, in accordance with the analytical prediction derived above. The numerical simulation accurately reproduces this nontrivial evolution, including the rapid dilution of the central charge density and the outward displacement of the boundary separating regions of opposite charge. The evolution of $\E^x$ is displayed in the upper-middle panel of Fig.~\ref{fig:hydrogubser}. The electric field vanishes at the origin and develops extrema at finite transverse radii. As the fluid expands, the magnitude of the electric field decreases and its extrema move toward larger radii. $\B^{\eta_S}$, displayed in the upper-right panel, also exhibits a nontrivial spatial dependence. Unlike the transverse magnetic fields considered in the Bjorken benchmark, its evolution is influenced by both longitudinal and transverse expansion. The initially concentrated magnetic field rapidly decreases in magnitude, while its spatial profile changes as the system expands. %The numerical results closely follow the analytical solution throughout this evolution.

All panels in Fig.~\ref{fig:hydrogubser} show good agreement between the simulation results and the corresponding analytical solutions, indicating that the numerical code correctly describes the transverse hydrodynamic evolution in the presence of finite electric charge and electromagnetic fields.

\begin{figure*}[!htbp]
    \centering
    \includegraphics[width=0.329\textwidth]{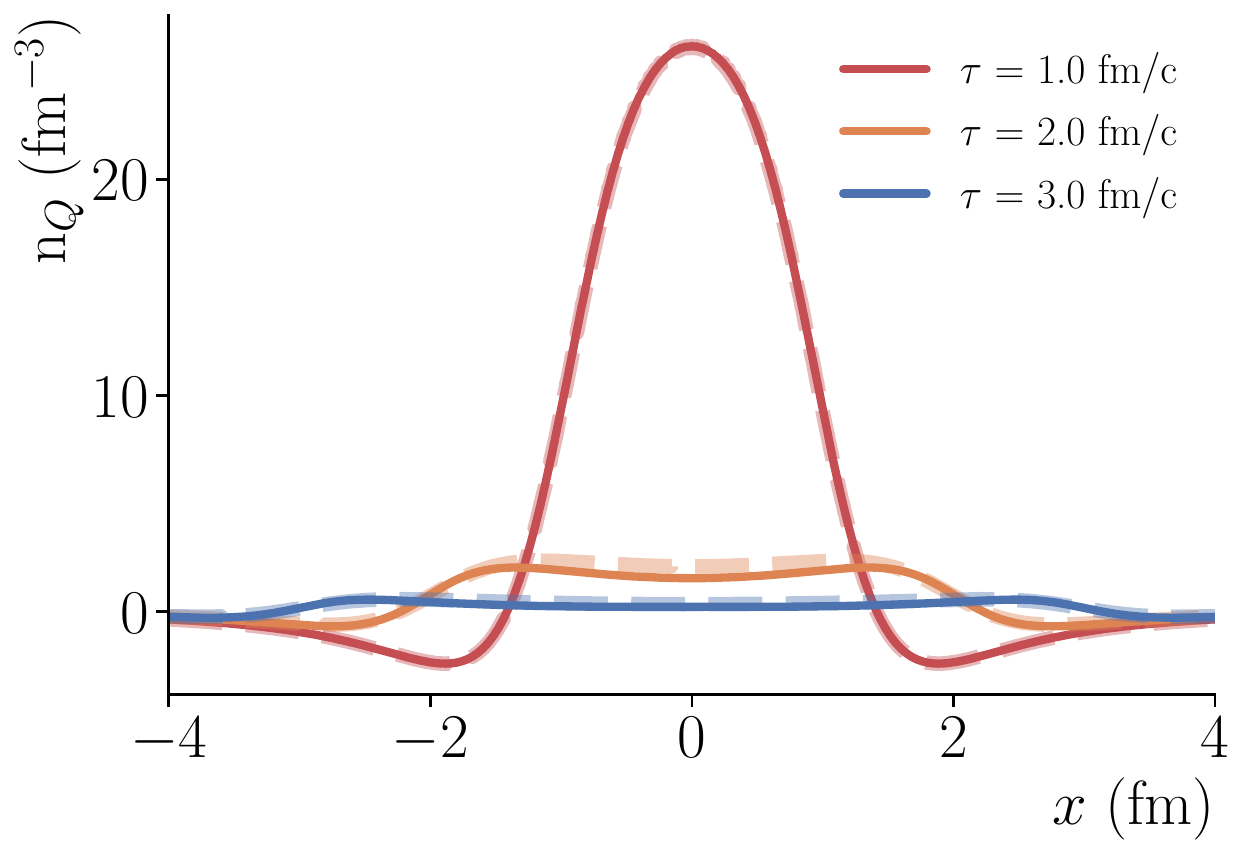}
    \includegraphics[width=0.329\textwidth]{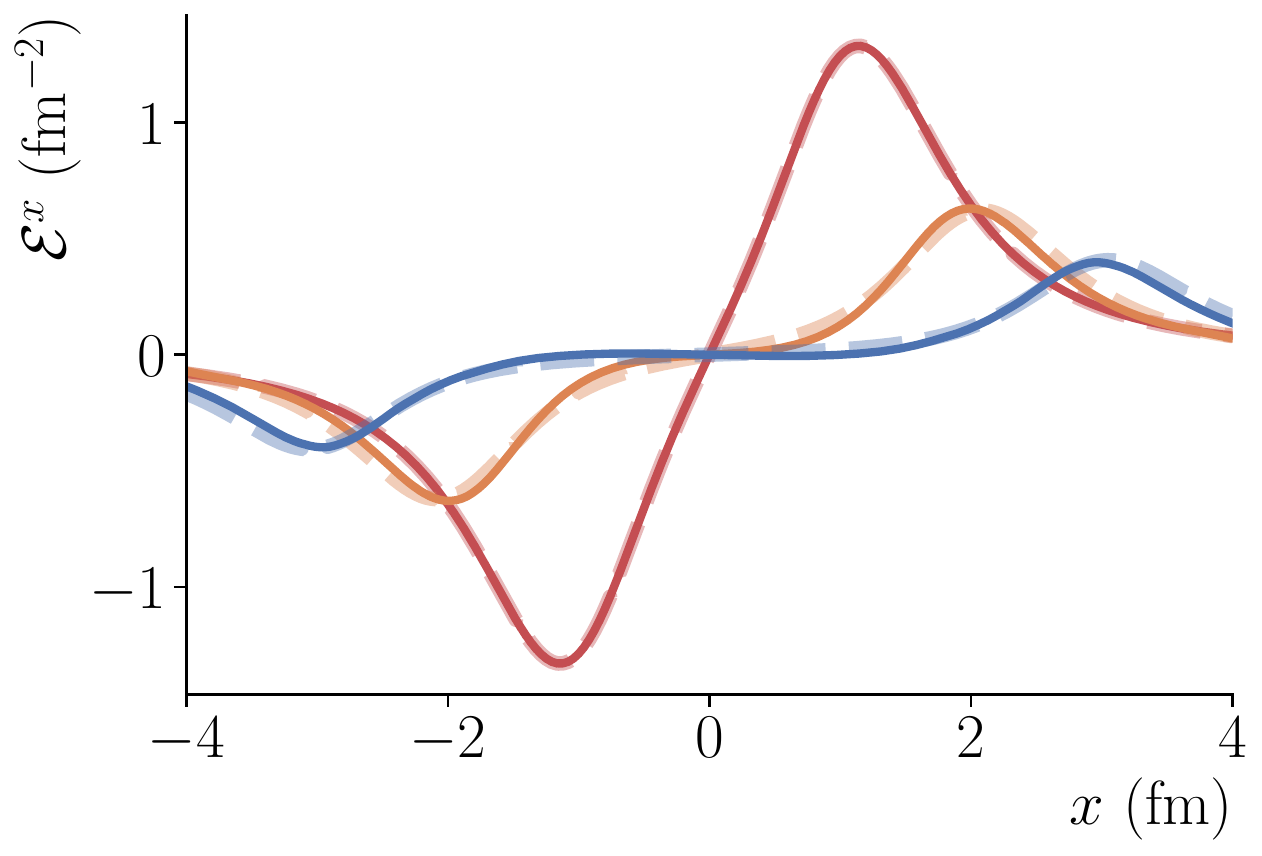}
    \includegraphics[width=0.329\textwidth]{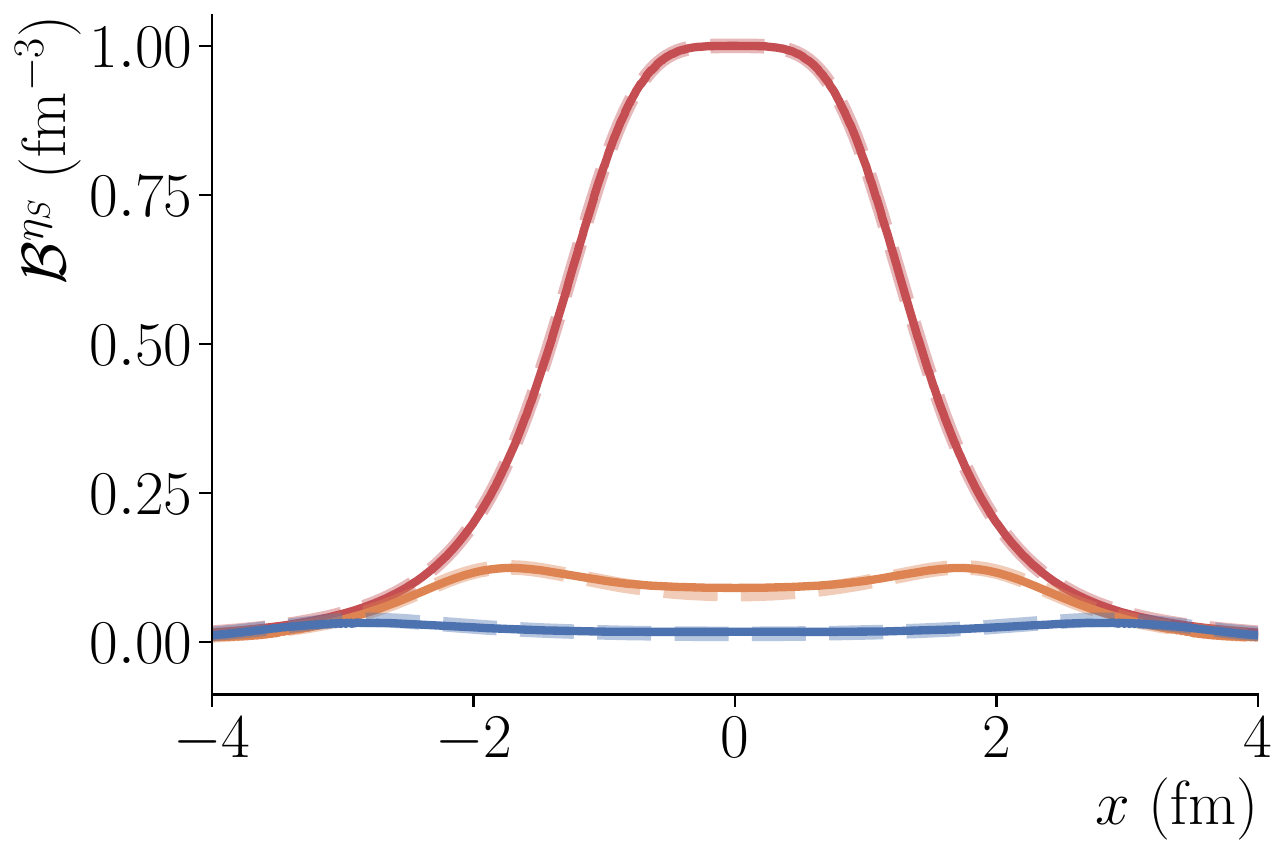}\\
    \includegraphics[width=0.329\textwidth]{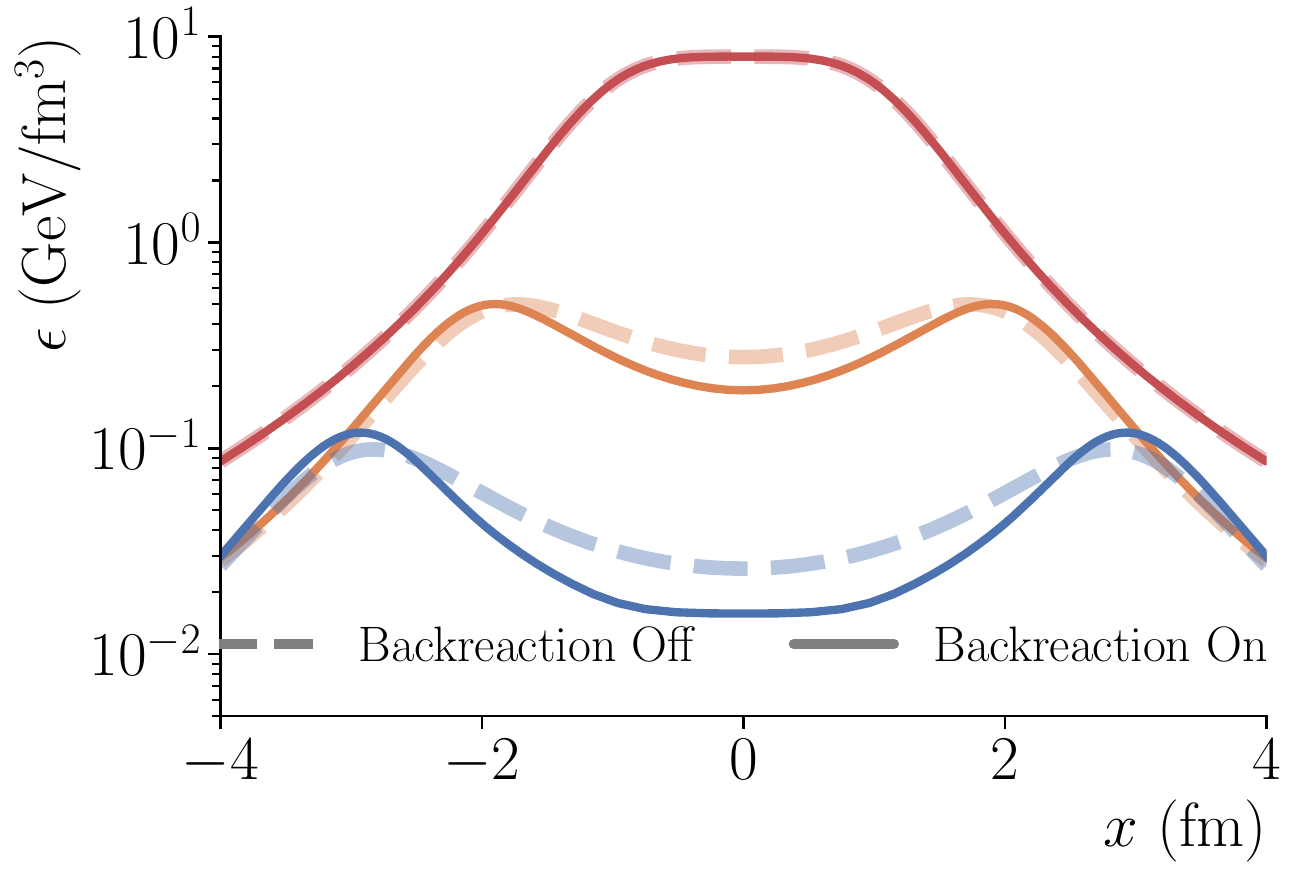}
    \includegraphics[width=0.329\textwidth]{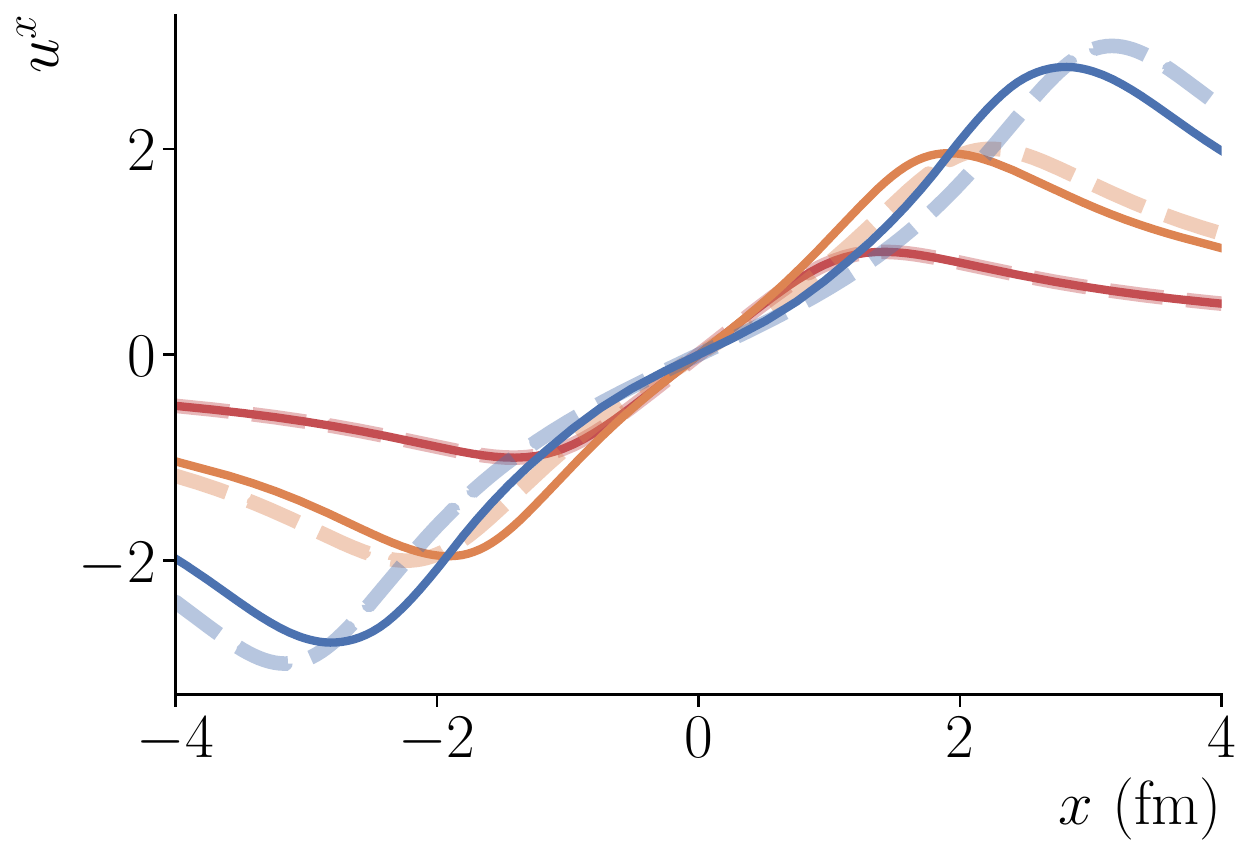}
    \includegraphics[width=0.329\textwidth]{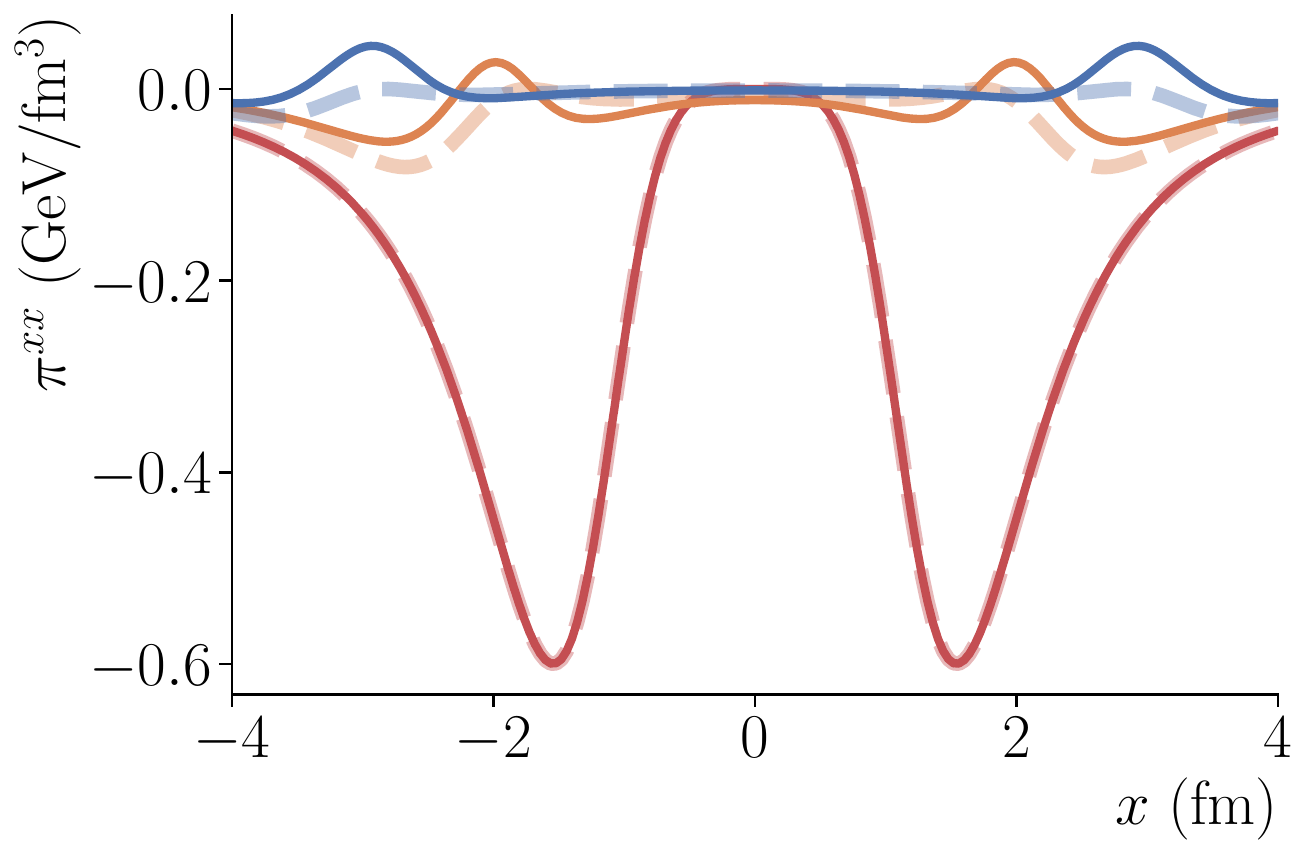}
    \caption{Gubser profiles along the $x$-axis at $\tau=1$, $2$, and $3~\mathrm{fm}/c$, with (solid curves) and without (dashed curves) electromagnetic backreaction.}
    \label{fig:hydrogubserbackon}
\end{figure*}
\section{Electromagnetic Backreaction}

\label{sec:backreaction}

Having tested the numerical evolution on prescribed hydrodynamic backgrounds, we now consider the response of the fluid to the electromagnetic force. The analytical configurations provide a convenient starting point for this calculation, since their initial charge and electromagnetic fields already satisfy Maxwell's constraints. The self-consistent evolution of electromagnetic fields and a dissipative relativistic fluid has previously been
investigated in Ref.~\cite{Dash:2022xkz}, considering
a transversely homogeneous system. Here, we investigate electromagnetic backreaction in the presence of both longitudinal and transverse expansion, allowing us to study its effects on the spatial structure of the transverse flow and shear-stress tensor. For this purpose, we employ the Gubser configuration of the previous section and evaluate the hydrodynamic solution and the electromagnetic fields of Eqs.~\eqref{eq:configsgub1} and \eqref{eq:configsgub2} at $\tau_0=1~\mathrm{fm}/c$ and use them as initial conditions for the coupled equations of motion, including the electromagnetic source in Eq.~\eqref{eq:motion}. The numerical parameters are the same as in Table~\ref{tab:used-parameters-2d}, and we continue to neglect charge diffusion. In this case, the analytical electromagnetic solution in the Gubser background is no longer an exact solution to the equations being evolved, however, it provides a reference against which we can isolate the changes resulting from electromagnetic back-reaction.

Figure~\ref{fig:hydrogubserbackon} compares spatial profiles along the $x$-axis at three proper times. In the reference solution (dashed curves), the electromagnetic fields evolve on the prescribed Gubser flow. The numerical evolution (solid curves) starts from the same initial conditions at $\tau_0=1~\mathrm{fm}/c$ and includes the Lorentz force in the fluid momentum equation.

At the times shown, the electric charge density $n_Q$ and the electric and magnetic field profiles remain close to the reference solution. The effect of backreaction is more evident in the hydrodynamic profiles. At $\tau=2$ and $3~\mathrm{fm}/c$, the energy density exhibits two off-center peaks in both evolutions. Including the Lorentz force deepens the minimum at $x=0$, while the energy density near the peaks remains close to its reference value.

The modification of the energy density profile is accompanied by significant changes in the transverse flow. At
$\tau=3~\mathrm{fm}/c$, for example, the electromagnetic interaction enhances $|u^x|$ at intermediate transverse distances, around $|x|\simeq 2~\mathrm{fm}$, while suppressing it at larger distances. As a result, the maximum of $|u^x|$ is displaced toward the origin. Thus, the electromagnetic force modifies the spatial structure of the transverse expansion, affecting its evolution across the system. These modifications are also reflected in the shear-stress tensor, whose evolution is sensitive to the velocity gradients. In particular, at $\tau=3~\mathrm{fm}/c$, $\pi^{xx}$ develops pronounced positive peaks near $|x|\simeq 3~\mathrm{fm}$, where the corresponding reference solution is nearly vanishing.

The redistribution of transverse flow can be understood qualitatively from the spatial structure of the electromagnetic force. Since charge diffusion is neglected, the Lorentz force acting on the fluid reduces to $n_Q\E^\alpha$. In the initial configuration, the radial electric field is directed outward, whereas the electric charge density changes sign at a finite transverse radius. The electromagnetic force therefore initially favors the expansion of the fluid in the inner region and opposes it in the outer region. This competing effect is consistent with the observed redistribution of the transverse flow.

We further note that, in the absence of charge diffusion, there is no explicit electromagnetic contribution to the comoving energy equation, Eq.~\eqref{eq:energydensity}. The modifications of the energy density are therefore a consequence of the changes in the collective expansion
and in the evolution of the dissipative stresses. This is particularly interesting at the origin, where the electric field and, consequently, the Lorentz force vanish by symmetry. Nevertheless, the electromagnetic acceleration
of the surrounding fluid modifies the velocity gradients in this region and can significantly affect the rate at which the central energy density decreases.

Perhaps the most remarkable feature of these results is that the appreciable modifications of the hydrodynamic evolution are accompanied by comparatively small changes in the electromagnetic field profiles. In several investigations of electromagnetic fields in relativistic heavy-ion collisions, the influence of the expanding medium on the electromagnetic fields is taken into account while their backreaction on the fluid is neglected~\cite{Huang:2022qdn,Huang:2024aob}. Our results illustrate a potential limitation of this approximation: although the evolution of the electromagnetic fields is reasonably well reproduced on a prescribed hydrodynamic background in this particular configuration, neglecting their influence on the fluid leads to appreciable changes in the hydrodynamic profiles. These results demonstrate that electromagnetic fields generated by charges carried by the fluid can have a significant impact on its collective dynamics, even in the absence of charge diffusion.

The relatively small changes observed in the electromagnetic field profiles should, however, be interpreted in light of the approximations adopted in this work. In the absence of charge diffusion, the feedback of the fluid on the electromagnetic fields occurs exclusively through changes in the convective electric current. In a medium with finite electrical conductivity, the electromagnetic fields induce additional currents whose evolution depends on the local thermodynamic and electromagnetic properties of the fluid. These currents not only modify the evolution of the electromagnetic fields and the transport of electric charge but also introduce additional mechanisms of energy and momentum exchange between the fluid and the fields. We therefore expect a considerably richer interplay between the hydrodynamic and electromagnetic sectors in the presence of charge diffusion. The results obtained here motivate further investigations of these effects in more realistic simulations of relativistic heavy-ion collisions.

\subsection*{Switching Hypersurfaces}

The modifications of the hydrodynamic evolution induced by the
electromagnetic fields, discussed in the previous subsection, can
have important consequences for the calculation of hadronic
observables in heavy-ion collisions. In particular, changes in the
spacetime evolution of the energy density affect the hypersurface
on which the fluid is converted into particles. In this subsection,
we investigate how electromagnetic backreaction modifies this
hypersurface.

In hybrid models of heavy-ion collisions, the transition from a
hydrodynamic description to a microscopic particle-based description is usually performed at a prescribed value of the energy density (or temperature),
$\epsilon_{\rm sw}$, referred to as the switching energy density.
This condition defines a spacetime hypersurface $\Sigma$,
\begin{equation}
    \Sigma:\quad
    \epsilon(\tau,x,y,\eta_S)=\epsilon_{\rm sw},
\end{equation}
on which the hydrodynamic fields are evaluated and used to convert
the fluid into individual particles, a procedure known as
particlization \cite{Huovinen:2012is}. The momentum distribution of each particle species
is determined using the Cooper--Frye
formula~\cite{CooperFrye1974},
\begin{equation}
    E\frac{d^3N_i}{d^3p}
    =
    \frac{g_i}{(2\pi)^3}
    \int_{\Sigma} d\sigma_\mu\,p^\mu f_i(x,p),
\end{equation}
where $g_i$ is the degeneracy factor of particle species $i$,
$d\sigma_\mu$ is the hypersurface element, $p^\mu$ is the
particle four-momentum, and $f_i(x,p)$ is the corresponding
phase-space distribution, including possible deviations from
local equilibrium. In practice, particles are sampled from these
distributions using Monte Carlo methods.\footnote{Examples of
particle samplers include iSS~\cite{SHEN201661},
iS3D~\cite{MCNELIS2021107604}, and
BQSSampler~\cite{pala2025nuclearconfectionery}.}

For Gubser flow, the switching hypersurface is constructed from
the analytical hydrodynamic solution by numerically determining
the values of the de Sitter coordinates $(\rho,\theta)$ that
satisfy the switching condition and subsequently mapping them
back to Milne coordinates. In the SPH simulations, the energy
density of a given SPH particle does not generally coincide
with $\epsilon_{\rm sw}$ at a discrete time step. The location
of the switching hypersurface and the corresponding
hydrodynamic fields are therefore determined by linear
interpolation between consecutive time steps during which
the energy density crosses the switching value.

\begin{figure}[t]
    \centering
    \includegraphics[width=\linewidth]{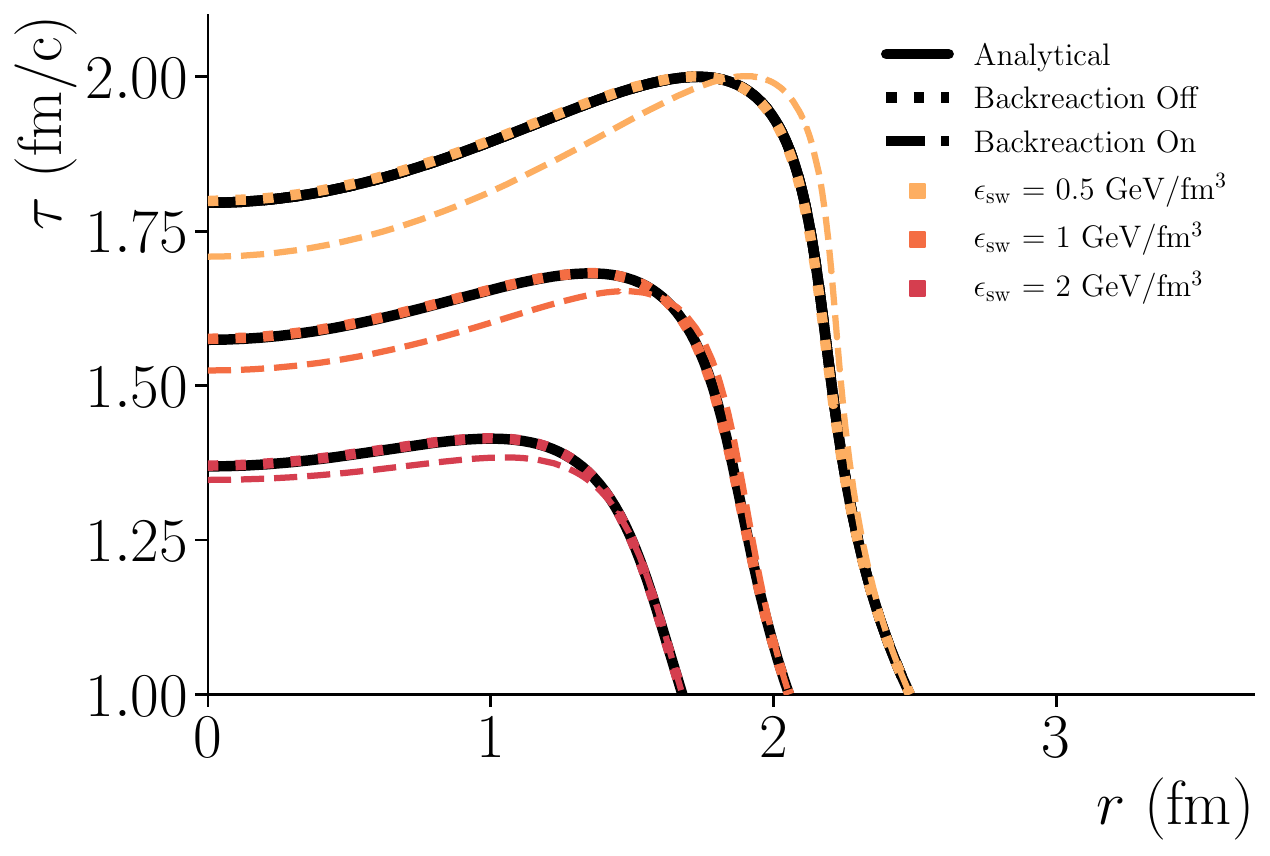}
    \caption{Switching hypersurfaces corresponding to
    $\epsilon_{\rm sw}=0.5$, $1$, and $2~\mathrm{GeV/fm^3}$,
    obtained from the analytical Gubser solution (solid curves),
    the numerical evolution without electromagnetic backreaction
    (dotted curves), and the numerical evolution including
    electromagnetic backreaction (dashed curves).}
    \label{fig:freezeout}
\end{figure}

Figure~\ref{fig:freezeout} compares the switching hypersurfaces
obtained from the numerical simulations with and without
electromagnetic backreaction, together with those constructed
from the analytical Gubser solution, for three values of the
switching energy density,
$\epsilon_{\rm sw}=0.5$, $1$, and $2~\mathrm{GeV/fm^3}$.
The agreement between the analytical solution and the numerical
results obtained without backreaction provides an additional
benchmark of our numerical implementation, testing its ability
to reconstruct constant-energy-density hypersurfaces.

When electromagnetic backreaction is included, the switching
hypersurfaces deviate from those obtained from Gubser flow.
For $\epsilon_{\rm sw}=2$ and $1~\mathrm{GeV/fm^3}$, the
switching hypersurfaces are displaced towards smaller proper
times. For the lowest switching energy density considered,
$\epsilon_{\rm sw}=0.5~\mathrm{GeV/fm^3}$, a qualitatively
different behavior is observed. While the switching condition
is reached at earlier proper times in the central region
($r<2~\mathrm{fm}$), it is reached at later proper times
in the region between $r=2$ and $3~\mathrm{fm}$. These results are consistent with the modifications of the
energy-density profiles displayed in
Fig.~\ref{fig:hydrogubserbackon}, which become increasingly
pronounced as the system evolves. Consequently, the effects
of electromagnetic backreaction on the switching hypersurface
are more pronounced for lower values of the switching energy
density. Furthermore, the results demonstrate that the
electromagnetic fields do not simply induce an overall shift in the switching proper time, but can also modify the shape
of the switching hypersurface.

Since both the geometry of the switching hypersurface and the hydrodynamic fields evaluated on it enter the Cooper--Frye formula, these modifications may have consequences for the resulting particle momentum distributions. A quantitative
investigation of such effects is left for future work.

\section{Conclusions and Outlook}

\label{sec:conclusions}

In this work, we developed a $(3+1)$-dimensional numerical framework based on the smoothed particle hydrodynamics (SPH) method that simultaneously solves Maxwell's equations and the equations of motion of relativistic viscous hydrodynamics. To validate our implementation, we derived exact solutions of Maxwell's equations for finite electric charge densities transported by Bjorken and Gubser flows. In these analytical constructions, charge diffusion and electromagnetic backreaction on the fluid are neglected. The numerical results reproduce both the exact electromagnetic
field configurations and the semi-analytical viscous hydrodynamic profiles with good accuracy. These solutions provide complementary benchmarks for the evolution of electromagnetic fields generated by charges carried by a relativistic fluid, accounting for both longitudinal and transverse expansion.

We subsequently employed the Gubser configuration as an initial condition to investigate electromagnetic backreaction on the fluid. Our results demonstrate that electromagnetic fields generated by charges carried by the fluid can appreciably modify its collective dynamics, even in the absence of charge diffusion. In particular, the electromagnetic interaction redistributes the transverse flow, modifies the spatial structure of the shear-stress tensor, and enhances the depletion of energy density in the central region of the fluid. Although the electromagnetic field does not contribute explicitly to the comoving energy equation in the absence of charge diffusion, its influence on the collective expansion and velocity gradients modifies the local energy density and dissipative stresses.

While electromagnetic backreaction appreciably modifies the hydrodynamic evolution, its effects on the electric charge density and electromagnetic field profiles remain comparatively small in the configurations investigated here. This observation should be interpreted in light of the absence of charge diffusion in our calculations. In a conducting fluid, the electric field induces additional currents that modify the transport of electric charge and the evolution of the electromagnetic fields. These currents also provide further channels for energy and momentum exchange between the fluid and the electromagnetic fields, while introducing couplings between the dissipative currents.

A natural extension of the present work is therefore to incorporate the dynamics of the charge-diffusion current, following the more general formulations of second-order resistive dissipative magnetohydrodynamics developed in Refs.~\cite{Denicol:2019iyh,Panda:2021pvq,Kushwah:2025jsb}. Some of these effects have already been investigated numerically in longitudinally expanding systems~\cite{Dash:2022xkz}. Extending such studies to systems with transverse expansion may reveal a considerably richer interplay between the hydrodynamic and electromagnetic degrees of freedom.

Ultimately, the numerical framework developed in this work provides a basis for investigating the self-consistent evolution of electromagnetic fields generated by both spectator charges and charges carried by the QGP, and for assessing their impact on the collective dynamics and final-state observables of relativistic heavy-ion collisions.

\section{Acknowledgments}
The authors thank Dimitri Kharzeev and Matthew Luzum for enlightening discussions. V.~S.~F. acknowledges financial support from FAPESP grants 2024/07064-9, 2020/08937-5, 2018/24720-6. J.~O.~S.~acknowledges financial support from CAPES grants 88887.816489/2023-00 and 88887.685547/2022-00. K.P.P acknowledges financial support from FAPESP grants 2024/08903-4 and 2020/15893-4. A.~V.~G. acknowledges support from CNPq through the INCT-FNA grant 408419/2024-5, the Universal Grant 405458/2025-8 and the National Laboratory for Scientific Computing (LNCC/MCTI, Brazil), through the ambassador program (UFGD, subproject SADFT), for providing HPC resources of the SDumont supercomputer. G.~S.~D.~is supported by CNPq through the grant 307761/2022-3 and acknowledges the support of CNPq and FAPERJ via the INCT-FNA grant 408419/2024-5. F. G. acknowledges support from FAPESP through grant 2018/24720-6) and INCT-FNA grant 464898/2014-5.

\bibliographystyle{apsrev4-1}
\bibliography{main.bib} 

\appendix
\begin{widetext}

\section{Transformation from Gubser coordinates to Milne coordinates}
\label{app:gubser_to_cartesian_milne}

To evaluate the reference Gubser profiles in the same coordinates as the numerical code, we need the Jacobian of the transformation from Cartesian Milne to de Sitter coordinates. Defining
\begin{equation}
    A(\rho,\theta)
    \equiv
    \cosh\rho-\sinh\rho\cos\theta ,
\end{equation}
the relevant Jacobian in Cartesian Milne coordinates is
\begin{equation}
    \frac{\partial \hat{x}^{\alpha}}{\partial x^\mu}
    =
    \begin{pmatrix}
        qA
        &
        -q\sin\theta\,\dfrac{x}{r}
        &
        -q\sin\theta\,\dfrac{y}{r}
        &
        0
        \\[10pt]
        -q\dfrac{\sin\theta}{\cosh\rho}
        &
        q\dfrac{A}{\cosh\rho}\dfrac{x}{r}
        &
        q\dfrac{A}{\cosh\rho}\dfrac{y}{r}
        &
        0
        \\[12pt]
        0
        &
        -\dfrac{y}{r^2}
        &
        \dfrac{x}{r^2}
        &
        0
        \\[12pt]
        0 & 0 & 0 & 1
    \end{pmatrix},
\end{equation}
where the rows are ordered as \((\rho,\theta,\phi,\eta_S)\) and the columns as \((\tau,x,y,\eta_S)\). The apparent singularity at \(r=0\) is the usual coordinate singularity of the azimuthal angle. To illustrate how the Jacobian combines with the Weyl weights, consider the static Gubser flow
\begin{equation}
    \hat{u}^{\alpha}=(1,0,0,0),
    \qquad
    \hat{u}_{\alpha}=(1,0,0,0).
\end{equation}
Using the transformation above, one obtains
\begin{align}
    &u_\tau
    =
    \tau q A,
    \\[4pt]
    &u_x
    =
    -\tau q\sin\theta\,\frac{x}{r},
    \\[4pt]
    &u_y
    =
    -\tau q\sin\theta\,\frac{y}{r},
    \\[4pt]
    &u_{\eta_S}
    =
    0 .
\end{align}
Raising the index with the Cartesian Milne metric gives
\begin{align}
    &u^\tau
    =
    \tau q A,
    \\[4pt]
    &u^x
    =
    \tau q\sin\theta\,\frac{x}{r},
    \\[4pt]
    &u^y
    =
    \tau q\sin\theta\,\frac{y}{r},
    \\[4pt]
    &u^{\eta_S}
    =
    0 .
\end{align}
Equivalently, the transverse flow is radial,
\begin{equation}
    u^x = u^r\frac{x}{r},
    \qquad
    u^y = u^r\frac{y}{r},
\end{equation}
with
\begin{equation}
    u^\tau = \cosh\kappa,
    \qquad
    u^r = \sinh\kappa,
\end{equation}
and
\begin{equation}
    \tanh\kappa
    =
    \frac{2q^2\tau r}
    {1+q^2\tau^2+q^2r^2}.
\end{equation}

\section{Summary of the numerical evolution scheme}
\label{app:numericaleom}

In this appendix we outline how the evolution equations are organized numerically. The explicit algebraic formulas for the matrix coefficients appearing in the implementation are lengthy and therefore omitted. The key idea is that all conservation and relaxation equations are recast into a form adapted to SPH evolution, where spatial derivatives are evaluated with the SPH kernel, and time derivatives arise from a closed set of ordinary differential equations for the SPH particles. For a tensor current satisfying
\begin{equation}
    d_\mu T^{\mu\nu} = S^\nu , \label{eq:conservationlaw}
\end{equation}
we define the SPH-weighted quantity
\begin{equation}
    \widetilde{T}^{\mu\nu}
    =
    \frac{\sqrt{-g}}{\sigma^*}T^{\mu\nu},
\end{equation}
where $\sigma^*$ denotes the SPH reference density. Using the continuity equation for $\sigma^*$, the conservation law can be recast as

\begin{equation}
\small
    \frac{d\widetilde{T}^{0\nu}}{dx^0}
    =
    \frac{1}{\sigma^*}
    \partial_i
    \left[
        \sqrt{-g}
        \left(
            T^{0\nu}v^i-T^{i\nu}
        \right)
    \right]
    -
    \Gamma^\nu_{\mu\beta}\widetilde{T}^{\mu\beta}
    +
    \widetilde{S}^{\nu},
\end{equation}
where $\widetilde S^\nu=\sqrt{-g}S^\nu/\sigma^*$. Here $d/dx^0=\partial_0+v^i\partial_i$ denotes the derivative along an SPH trajectory. On the right-hand side, we have only local tensor components, Christoffel-symbol contributions, and spatial derivatives, all of which are evaluated using SPH equations. Since
\begin{equation}
\begin{split}
    DT^{0\nu} &= u^0 \frac{d T^{0 \nu}}{d x^0} + u^\lambda\Gamma^{0}_{\lambda \beta} T^{\beta \nu} + u^\lambda\Gamma^{\nu}_{\lambda \beta} T^{0\beta} \\
    &=\frac{\sigma^* u^0}{\sqrt{-g}} \frac{d\tilde T^{0 \nu}}{dx^0} +  u^0T^{0 \nu} \left(\frac{1}{\sigma^*}\frac{d\sigma^*}{dx^0} - \frac{1}{\sqrt{-g}}\frac{d\sqrt{-g}}{dx^0}\right)+ u^\lambda\Gamma^{0}_{\lambda \beta} T^{\beta \nu} + u^\lambda\Gamma^{\nu}_{\lambda \beta} T^{0\beta} ,
\end{split}
\label{eq:DT0ISPH}
\end{equation}
we can equate two representations of $DT^{0\nu}$: the first is obtained by differentiating the constitutive expression for $T^{0\nu}$ in terms of the dynamical fields, and the second is obtained from the conservation law using the preceding equations. The latter contains only known local fields and spatial derivatives, since the derivative of $\sigma^*$ follows from its continuity equation. In this way, we can, for example, obtain the equations of motion for $Du^\alpha$ from the fluid energy-momentum tensor $T^{\mu \nu}_H$ and the source term $S^\nu = F^{\nu \lambda}(J_Q)_\lambda$ arising from the electromagnetic field. For the benchmark tests, we set $S^\nu = 0$. Consequently, no additional unknown time derivatives appear. The same strategy can also be applied to vector currents. For
\begin{equation}
    d_\mu N^\mu = Q,
\end{equation}
we introduce
\begin{equation}
    \widetilde{N}^{\mu}
    =
    \frac{\sqrt{-g}}{\sigma^*}N^\mu,
\end{equation}
leading to
\begin{equation}
    \frac{d\widetilde{N}^{0}}{dx^0}
    =
    \frac{1}{\sigma^*}
    \partial_i
    \left[
        \sqrt{-g}
        \left(
            N^0v^i-N^i
        \right)
    \right]
    +
    \widetilde{Q},
\end{equation}
where $\widetilde Q=\sqrt{-g}Q/\sigma^*$. The corresponding comoving derivative is
\begin{equation}
\begin{split}
    DN^0 = \frac{\sigma^* u^0}{\sqrt{-g}} \frac{d\tilde N^0}{dx^0} + u^0N^0 \left(\frac{1}{\sigma^*}\frac{d\sigma^*}{dx^0} - \frac{1}{\sqrt{-g}}\frac{d\sqrt{-g}}{dx^0}   \right) + u^\lambda\Gamma^{0}_{\lambda \beta} N^\beta .
\end{split}
\label{eq:dn0}
\end{equation}
To understand the structure of the hydrodynamic inversion, note that for any tensor $A$ the spatially projected derivative may be expressed as
\begin{equation}
    \nabla^\alpha A=\frac{\Delta^{\alpha0}}{u^0}DA
    +\left(\Delta^{\alpha i}-\frac{\Delta^{\alpha0}u^i}{u^0}\right)d_i A.
\end{equation}
This follows by eliminating $d_0 A$ in favor of the comoving derivative and the spatial covariant derivatives. In particular,
\begin{equation}
    \theta=\frac{Du^0}{u^0}+d_i u^i-\frac{u^i}{u^0}d_i u^0,
\end{equation}
so that the expansion rate, and similarly the shear tensor, depend linearly on the unknown four-acceleration. When using Eq.~\eqref{shear}, the full comoving derivative of the shear-stress tensor is recovered from its projected derivative by differentiating $u_\mu\pi^{\mu\nu}=0$:
\begin{equation}
    D\pi^{\mu\nu}=\Delta^{\mu\nu}_{\alpha\beta}D\pi^{\alpha\beta}
       -u^\mu\pi^{\nu\lambda}Du_\lambda-u^\nu\pi^{\mu\lambda}Du_\lambda.
\end{equation}
In this way the normalization and orthogonality conditions can be incorporated directly into the inversion. In the numerical scheme the hydrodynamic equations are arranged so that the remaining comoving derivatives are expressed as linear functions of the four-acceleration. For a generic dynamical scalar quantity $A$ we write schematically
\begin{equation}
    DA
    =
    (M_A)_\alpha D u^\alpha
    +
    F_A ,
\end{equation}
and analogously for vector and tensor quantities,
\begin{equation}
    DA^\mu
    =
    (M_A)^\mu{}_\alpha D u^\alpha
    +
    (F_A)^\mu ,
\end{equation}
\begin{equation}
    DA^{\mu\nu}
    =
    (M_A)^{\mu\nu}{}_\alpha D u^\alpha
    +
    (F_A)^{\mu\nu}.
\end{equation}
Substituting these relations into the dynamical equations and imposing $u_\alpha Du^\alpha=0$ yields a linear system for the four-acceleration. The projected momentum equation has only three independent components, so the normalization condition supplies the fourth equation when working with all four components. Denoting the resulting matrix and source by $M$ and $F$, we write
\begin{equation}
    M^\alpha{}_\beta D u^\beta = F^\alpha ,
\end{equation}
or, provided that the resulting matrix is nonsingular,
\begin{equation}
    D u^\beta
    =
    (M^{-1})^\beta{}_\alpha F^\alpha .
\end{equation}
Once $D u^\mu$ is determined, the comoving derivatives of all other fields follow directly. Finally, the ordinary time derivatives advanced in the code are obtained from the definition of the comoving covariant derivative. For a generic tensor quantity,
\small
\begin{equation}
    DA^{\mu\cdots}{}_{\nu\cdots}
    =
    u^0
    \frac{dA^{\mu\cdots}{}_{\nu\cdots}}{dx^0}
    +
    \text{Christoffel-symbol terms},
\end{equation}
\normalsize
so that
\small
\begin{equation}
    \frac{dA^{\mu\cdots}{}_{\nu\cdots}}{dx^0}
    =
    \frac{
        DA^{\mu\cdots}{}_{\nu\cdots}
        -
        \text{Christoffel-symbol terms}
    }{u^0}.
\end{equation}
\normalsize
The particle positions evolve according to
\begin{equation}
    \frac{dx^\mu}{dx^0}
    =
    \frac{u^\mu}{u^0}.
\end{equation}
In summary, spatial gradients are evaluated using the SPH formulas, the four-acceleration is obtained by solving the linear system given above, and the time derivatives of all hydrodynamic and electromagnetic variables are then advanced using the selected time integrator. Further details about these equations are available in ref. \cite{francao2026}. 

\subsection{Inverting Maxwell's Equations}

In the Milne coordinates used by the code, $g_{0i}=0$. Taking the comoving covariant derivative of the expressions for the field tensors $F^{\mu\nu}$ and $G^{\mu\nu}$ in Eqs.~\eqref{eq:fmunu} and~\eqref{eq:gmunu}, respectively, yields
\begin{align}
    DF^{0i}
    &= \left(u^i \delta^0_\alpha - u^0 \delta^i_\alpha\right) D\E^\alpha
    + \left(\E^0 \delta^i_\alpha - \E^i \delta^0_\alpha
    + \varepsilon^{0ijk} g_{j\alpha} \B_k\right) Du^\alpha
    + \varepsilon^{0ijk} u_j g_{k\alpha} D\B^\alpha,
    \label{eq:E1} \\
    DG^{0i}
    &= \left(u^i \delta^0_\alpha - u^0 \delta^i_\alpha\right) D\B^\alpha
    + \left(\B^0 \delta^i_\alpha - \B^i \delta^0_\alpha
    - \varepsilon^{0ijk} g_{j\alpha} \E_k\right) Du^\alpha
    - \varepsilon^{0ijk} u_j g_{k\alpha} D\E^\alpha.
    \label{eq:B1}
\end{align}
The electric and magnetic field four-vectors satisfy the orthogonality conditions
\begin{align}
    u_\mu \E^\mu &= 0, \\
    u_\mu \B^\mu &= 0.
\end{align}
Taking the comoving derivative of these conditions gives
\begin{align}
    \E_\mu Du^\mu + u_\mu D\E^\mu &= 0, \label{eq:E2} \\
    \B_\mu Du^\mu + u_\mu D\B^\mu &= 0. \label{eq:B2}
\end{align}
Equations~\eqref{eq:E2} and~\eqref{eq:E1} form one system of four equations, and Eqs.~\eqref{eq:B2} and~\eqref{eq:B1} form another. In matrix form, these systems read
\begin{align}
    D\vec F &= M^F_\E D\vec\E + M^F_U D\vec u + M^F_\B D\vec\B,
    \label{eq:E3} \\
    D\vec G &= M^G_\B D\vec\B + M^G_U D\vec u + M^G_\E D\vec\E,
    \label{eq:B3}
\end{align}
where the column vectors are
\begin{align}
    D\vec F &= (0, DF^{01}, DF^{02}, DF^{03})^{T}, \\
    D\vec G &= (0, DG^{01}, DG^{02}, DG^{03})^{T}, \\
    D\vec\E &= (D\E^0, D\E^1, D\E^2, D\E^3)^{T}, \\
    D\vec\B &= (D\B^0, D\B^1, D\B^2, D\B^3)^{T}.
\end{align}
The coefficient matrices in Eq.~\eqref{eq:E3} have components
\begin{align}
\small
    (M^F_\E)^0_\alpha &= -u_\alpha, &
    (M^F_\E)^i_\alpha &= u^i \delta^0_\alpha - u^0 \delta^i_\alpha, \\
    (M^F_U)^0_\alpha &= -\E_\alpha, &
    (M^F_U)^i_\alpha &= \E^0 \delta^i_\alpha - \E^i \delta^0_\alpha
    + \varepsilon^{0ijk} g_{j\alpha} \B_k, \\
    (M^F_\B)^0_\alpha &= 0, &
    (M^F_\B)^i_\alpha &= \varepsilon^{0ijk} u_j g_{k\alpha}.
\end{align}
The corresponding matrices in Eq.~\eqref{eq:B3} have components
\begin{align}
    (M^G_\B)^0_\alpha &= -u_\alpha, &
    (M^G_\B)^i_\alpha &= u^i \delta^0_\alpha - u^0 \delta^i_\alpha, \\
    (M^G_U)^0_\alpha &= -\B_\alpha, &
    (M^G_U)^i_\alpha &= \B^0 \delta^i_\alpha - \B^i \delta^0_\alpha
    - \varepsilon^{0ijk} g_{j\alpha} \E_k, \\
    (M^G_\E)^0_\alpha &= 0, &
    (M^G_\E)^i_\alpha &= -\varepsilon^{0ijk} u_j g_{k\alpha}.
\end{align}
Since $D\vec u$ is already known at this stage, we define
$\vec{\mathcal{F}} = D\vec F - M^F_U D\vec u$ and
$\vec{\mathcal{G}} = D\vec G - M^G_U D\vec u$.
Equations~\eqref{eq:E3} and~\eqref{eq:B3} then become
\begin{align}
    \vec{\mathcal{F}} &= M^F_\E D\vec\E + M^F_\B D\vec\B, \\
    \vec{\mathcal{G}} &= M^G_\B D\vec\B + M^G_\E D\vec\E.
\end{align}
Solving the first equation for $D\vec\E$ and substituting into the second gives a closed system for $D\vec\B$. Back-substitution then yields $D\vec\E$:
\begin{align}
    D\vec\B
    &= \left(M^G_\B - M^G_\E (M^F_\E)^{-1} M^F_\B\right)^{-1}
       \left(\vec{\mathcal{G}} - M^G_\E (M^F_\E)^{-1} \vec{\mathcal{F}}\right), \\
    D\vec\E
    &= (M^F_\E)^{-1} \left(\vec{\mathcal{F}} - M^F_\B D\vec\B\right).
\end{align}
The inversion is well defined for a timelike fluid velocity on a spacelike constant-time hypersurface: the six temporal-spatial components of the two dual tensors specify the electromagnetic field uniquely, and the differentiated orthogonality conditions fix the remaining two components of the derivatives. The quantities $DF^{0i}$ and $DG^{0i}$ entering the inversion follow from Eqs.~\eqref{eq:inhomomax} and~\eqref{eq:homomax}, respectively. Using the conservation-law form in Eq.~\eqref{eq:conservationlaw}, we evaluate $DF^{0i}$ and $DG^{0i}$ following the same procedure as in Eq.~\eqref{eq:DT0ISPH}.

\section{Semi-analytical hydrodynamic solutions}
\label{app:semi_analytical_solutions}

In the absence of electromagnetic backreaction, the hydrodynamic reference solutions are obtained independently of the Maxwell sector. The symmetry of each flow reduces the Israel--Stewart equations to a small system of ordinary differential equations. The electromagnetic fields and charge density, in contrast, can depend on additional spatial coordinates and are given by the exact solutions in Sec.~\ref{sec:exactsolutions}.

For Bjorken flow, $u^\mu=(1,0,0,0)$ in Milne coordinates, and the expansion rate is $\theta=1/\tau$. The symmetry, tracelessness and orthogonality of the shear-stress tensor leave a single independent component, which we denote by $\pi_L=\pi^{\eta_S}{}_{\eta_S}$. The remaining nonzero mixed components are $\pi^x{}_x=\pi^y{}_y=-\pi_L/2$. Inserting these expressions into Eqs.~\eqref{eq:energydensity}, \eqref{bulk} and \eqref{shear}, we obtain
\begin{align}
    &\frac{d\epsilon}{d\tau}=-\frac{\epsilon+P+\Pi-\pi_L}{\tau},\\
    &\tau_\Pi\left(\frac{d\Pi}{d\tau}+\frac{\Pi}{\tau}\right)+\Pi=-\frac{\zeta}{\tau},\\
    &\tau_\pi\left(\frac{d\pi_L}{d\tau}+\frac{4\pi_L}{3\tau}\right)+\pi_L=\frac{4\eta}{3\tau}.
\end{align}
Here the sign of the shear contribution follows from using the mixed component $\pi_L$, for which $\pi^{\eta_S}{}_{\eta_S}=-\tau^2\pi^{\eta_S\eta_S}$. Together with the equation of state and the transport coefficients specified in the main text, these equations determine the Bjorken hydrodynamic reference solution.

For Gubser flow, the Weyl-rescaled hydrodynamic equations are solved in de Sitter coordinates, where $\hat u^\mu=(1,0,0,0)$ and the expansion rate is $2\tanh\rho$. Conformal symmetry implies $\hat\epsilon=3\hat P$ and $\hat\Pi=0$. The single independent shear component can again be chosen as $\hat\pi_L=\hat\pi^{\eta_S}{}_{\eta_S}$, with $\hat\pi^\theta{}_\theta=\hat\pi^\phi{}_\phi=-\hat\pi_L/2$. The corresponding equations for the conformal relaxation dynamics of Eq.~\eqref{shear} are
\begin{align}
    &\frac{d\hat\epsilon}{d\rho}=-\left[2(\hat\epsilon+\hat P)+\hat\pi_L\right]\tanh\rho,\\
    &\hat\tau_\pi\left(\frac{d\hat\pi_L}{d\rho}+\frac{8}{3}\hat\pi_L\tanh\rho\right)+\hat\pi_L=-\frac{4}{3}\hat\eta\tanh\rho,
\end{align}
where $\hat\tau_\pi=\tau_\pi/\tau$ and $\hat\eta=\tau^3\eta$. These equations are the symmetry reduction used in viscous Gubser-flow studies~\cite{PhysRevC.91.014903}. Once integrated in $\rho$, the hydrodynamic fields are transformed back to Milne coordinates using their Weyl weights and the Jacobian in Appendix~\ref{app:gubser_to_cartesian_milne}.

\section{Electromagnetic Field Units}
\label{app:units}

Our simulations use natural units $e=\hbar=c=k_B=1$, with lengths expressed in fm. It is important to distinguish this choice from the frequently used electromagnetic convention in which the elementary charge is $\sqrt{4\pi\alpha}$. The conversion follows from Coulomb's law: the magnitude of the force between two elementary charges separated by $r$ is
\begin{equation}
    e|\vec E|=\frac{e^2}{4\pi\epsilon_0r^2}.
\end{equation}
Since $e^2/(4\pi\epsilon_0)$ has dimensions of energy times length, the dimensionless fine-structure constant is
\begin{equation}
    \alpha=\frac{e^2}{4\pi\epsilon_0\hbar c}\simeq\frac{1}{137}.
\end{equation}
It follows that $e|\vec E|/(\hbar c)=\alpha/r^2$ for this configuration. Thus, in our units the electromagnetic field strength has dimensions of inverse length squared in a local orthonormal frame, whereas the electric charge density has dimensions of inverse length cubed. With $\mu_0\epsilon_0=c^{-2}=1$, the choice $e=1$ fixes
\begin{equation}
    \epsilon_0=\frac{1}{4\pi\alpha},\qquad \mu_0=4\pi\alpha.
\end{equation}
These are the constants entering the Maxwell equations in the numerical implementation. Coordinate components of the fields can carry additional powers of length because some of the coordinates (such as space-rapidity) are dimensionless.

\section{Ohmic Charge Transport and Electromagnetic Force Balance}
\label{app:nodiff}
The analytical constructions in Sec.~\ref{sec:exactsolutions} omit the electromagnetic force in order to preserve the prescribed hydrodynamic backgrounds. Here we discuss a more restrictive question: under what conditions can an electromagnetic field and a purely Ohmic current be present without modifying an already specified solution of the unforced fluid equations? Requiring the original hydrodynamic fields, including pressure and viscous stresses, to remain unchanged implies that the Lorentz force density must vanish separately. Keeping only the velocity profile fixed would not, in general, be sufficient to impose this condition, since modified hydrodynamic gradients could balance the force.

The spatial projection of the Lorentz force must therefore satisfy
\begin{equation}
    n_Q\E^\alpha+\varepsilon^{\alpha\beta\mu\nu}u_\beta\B_\mu V_{Q\nu}=0.
    \label{eq:bjorken_force_balance_app}
\end{equation}
Suppose that the charge diffusion current is purely Ohmic,
\begin{equation}
    V_Q^\mu=\sigma_Q\E^\mu,
    \label{eq:bjorken_ohmic_app}
\end{equation}
where $\sigma_Q$ is the electric conductivity. Substituting this relation into Eq.~\eqref{eq:bjorken_force_balance_app} and contracting with $\E_\alpha$ gives
\begin{equation}
    n_Q\E_\alpha\E^\alpha=0,
\end{equation}
because the term containing the Levi-Civita tensor vanishes by antisymmetry. For clarity, in a positively oriented orthonormal rest frame with $\varepsilon_{0123}=+1$ and the magnetic field defined by Eq.~\eqref{eq:dualhodge}, the spatial force reads $n_Q\boldsymbol{\E}-\boldsymbol{\B}\times\boldsymbol{V}_Q$ (with the usual Euclidean cross product). The covariant contraction above avoids any dependence on the convention for the magnetic three-vector.

Since $\E^\mu$ is orthogonal to a timelike vector, $\E_\alpha\E^\alpha\leq0$, with equality only for $\E^\mu=0$. Thus, wherever $n_Q\ne0$, vanishing spatial force implies $\E^\mu=0$ and consequently $V_Q^\mu=0$ for the purely Ohmic constitutive relation. Independently, preserving the original fluid energy equation requires the electromagnetic work term $-\E^\mu V_{Q\mu}=-\sigma_Q\E^\mu\E_\mu$ to vanish. For strictly positive conductivity this also requires a vanishing comoving electric field at points where $n_Q=0$.

These observations are conditional on preserving the entire unforced hydrodynamic solution and on the assumed Ohmic form of the current. They do not rule out charged flows in which the force is balanced by changes in the hydrodynamic gradients, or currents containing additional thermodynamic driving terms. Our fixed-background solutions instead allow a nonzero comoving electric field and explicitly neglect both diffusion and electromagnetic backreaction on the fluid.
\end{widetext}
\end{document}